\documentclass[11pt]{article}
\usepackage[utf8]{inputenc}
\usepackage[table]{xcolor} 
\usepackage{authblk}

\usepackage{hyperref}           
\hypersetup{
    colorlinks=true,
    linkcolor=blue,
    filecolor=magenta,      
    urlcolor=blue,
}

\newcommand{\tn}{\textnormal}
\newcommand{\mb}{\mathbb} \newcommand{\lp}{\left(}
\newcommand{\rp}{\right)} 
\newcommand{\ls}{\left[}
\newcommand{\rs}{\right]} 
\newcommand{\lb}{\left\lbrace}
\newcommand{\rb}{\right\rbrace} 
	
\newcommand{\mc}{\mathcal}

\usepackage{epsfig}
\usepackage{amsmath}

\usepackage[english]{babel}
\usepackage[normalem]{ulem}

\usepackage{amsthm}
\usepackage{amssymb}

\usepackage{booktabs}
\usepackage{multirow}

\usepackage{float}
\usepackage[T1]{fontenc}
\usepackage{graphicx}
\usepackage{epstopdf}
\usepackage{longtable}
\usepackage{color}
\definecolor{rred}{rgb}{0.7,0.0,0.2}
\definecolor{bblue}{rgb}{0.2,0.0,0.7}

\DeclareMathOperator\arctanh{arctanh}

\newcommand{\secref}[1]{Section \ref{sec:#1}}

\newtheorem{remark}{Remark}

\newcommand{\seclab}[1]{\label{sec:#1}}

\newcommand{\eqlab}[1]{\label{eq:#1}}
\renewcommand{\eqref}[1]{(\ref{eq:#1})}

\newcommand{\figref}[1]{Fig.~\ref{fig:#1}}
\newcommand{\figlab}[1]{\label{fig:#1}}

\newcommand{\remref}[1]{Remark~\ref{remark:#1}}
\newcommand{\remlab}[1]{\label{remark:#1}}

\DeclareMathOperator{\sech}{sech}

\makeatletter
\newcommand{\tpitchfork}{%
	\vbox{
		\baselineskip\z@skip
		\lineskip-.52ex
		\lineskiplimit\maxdimen
		\m@th
		\ialign{##\crcr\hidewidth\smash{$-$}\hidewidth\crcr$\pitchfork$\crcr}
	}%
}
\makeatother

\title{
\bf Three-timescale analysis reveals mechanisms for cycling between non-rapid eye movement sleep 
and rapid eye movement sleep in the Diniz Behn-Booth model
}

\author[1]{Rachel Bernasconi}
\author[2]{Gianne Derks}
\author[3]{Panagiotis Kaklamanos}
\author[1,4]{Anne C. Skeldon}
\affil[1]{\small School of Mathematics and Physics, University of Surrey, Guildford, UK}
\affil[2]{\small Mathematical Institute, Leiden University, Leiden, The Netherlands}
\affil[3]{\small Beyond Consulting LLC, WY, USA}
\affil[4]{\small UK Dementia Research Institute, Care Research and Technology Centre at Imperial College, London and the University of Surrey, Guildford, UK}

\date{\today}

\begin{document}
\maketitle

\pagestyle{myheadings}
\thispagestyle{plain}

\begin{abstract}
A core feature of human sleep is the switching between non-rapid eye movement sleep (NREMS) and rapid eye movement (REMS) on an approximately 90-minute cycle. The Diniz Behn-Booth (DBB) model is a system of first order differential equations describing the interactions of the main neuronal populations believed to regulate wake,  NREMS and REMS. The DBB model has been analysed as a two-timescale fast-slow system and as a map of sleep onset times. These approaches have provided insight on model dynamics, but do not fully explain three essential features. First, why NREMS-REMS cycling occurs for some parameters and not for others. Second, when NREMS-REMS cycling does occur, what determines the structure of NREMS-REMS cycling in a single night, including the initiation and termination of each REMS bout and, third, the relation between NREMS-REMS cycling and features of the sleep onset maps. Here, considering the DBB model as a three-timescale problem, we find additional geometric structure which organises the NREMS-REMS dynamics. This additional structure explains all three essential features and showcases complex phenomena that are possible in high-dimensional multiple-timescale neuronal systems, such as canard trajectories and canard explosions. Our new understanding of the DBB model gives a geometric explanation for differences between model-predicted and observed patterns of NREMS-REMS, and suggests ways to modify the DBB model to more accurately reflect human sleep.



\end{abstract}

\newpage

\section{Introduction} 

%
%
Sleep is an essential need for nearly all animals. Early definitions of sleep were based on behavioural characteristics, such as inactivity in a characteristic species-specific posture, reduced responsiveness
to external stimuli, and rapid reversibility (unlike anaesthesia) \cite{Pieron_1913, Tobler_1984}.  It has been suggested that even very simple animals sleep, including those with no central  nervous system \cite{Nath_2017}. Nevertheless,  a common view is that sleep is  `of the brain, by the brain and for the brain' \cite{Hobson_2005} and extensive research has uncovered regions of the brain and mechanisms that control the sleep-wake cycle.  Core tenets are that consolidated states of sleep and wake exist as a result of mutual inhibition between wake-promoting neurons, for example monoaminergic neurons, and sleep-promoting neurons found primarily in the ventrolateral preoptic region. Switching between states is determined by inputs from the circadian timing system and from signalling processes that monitor time awake.  These signalling processes are encapsulated in the concept of sleep homeostasis \cite{Saper_2005}, which argues that the longer we are awake, the greater our physiological need for sleep.  Homeostatic sleep pressure therefore accumulates during time awake, and dissipates while we sleep \cite{Borbely_1982}. 
Mathematical models that capture circadian rhythmicity and sleep homeostasis - for instance, the two-process model - provide the theoretical underpinning that frames much of our understanding of sleep regulation today \cite{Borbely_1982, Daan_1984, Borbely_2016, Skeldon_2025, Dijk_2026}.  Coupling circadian rhythmicity and sleep homeostasis with neuronal populations that promote wake and promote sleep provides further physiological, mechanistic understanding \cite{Phillips_2007,Skeldon_2014}.

However, sleep itself is not a single state. In the mid-20th century, researchers observed that during sleep there are periods when eyes perform regular oscillations. This state was formally characterised by Aserinsky \& Kleitman \cite{Aserinsky_1953,Aserinsky_1996}.  Sleep is now typically classified into non-rapid eye movement sleep (NREMS) and rapid eye movement sleep (REMS). While both NREMS and REMS are further broken down into sub-stages, these stages are less distinct than the NREMS / REMS binary classification \cite{Berry_2017}. For example, REMS is characterised by muscle atonia (total relaxation of muscles) and an 
electroencephalogram (EEG) that is similar enough to the waking EEG that REMS is sometimes called paradoxical sleep. 

 \begin{figure}[t!]
 \centering\includegraphics[scale = 0.8]{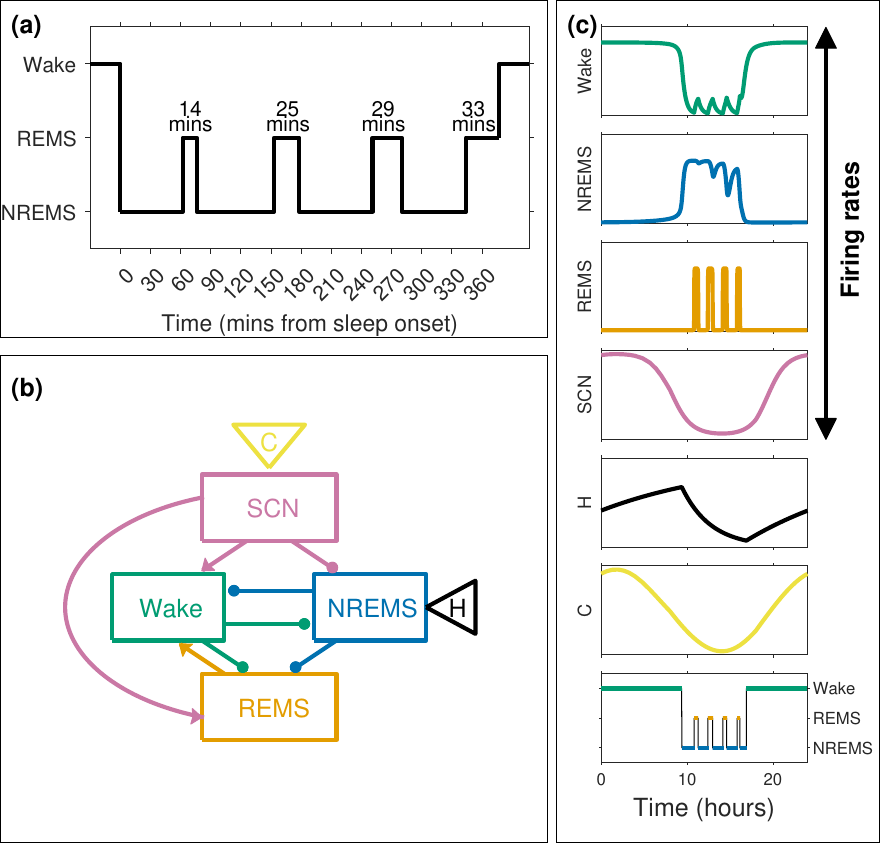} 
 \caption{{\bf Data and modelling of the wake and non rapid eye movement sleep (NREMS) --
 rapid eye movement sleep (REMS) cycle.}
 (a) Simplified human hypnogram showing the cycling between 
 NREMS and REMS across the night. The timings are based 
 on median NREMS and REMS bout lengths from Figure 2 of \cite{Cajochen2024}.  
 The duration of each REMS bout is given.
 (b) Interaction of the key
 neuronal populations in the Diniz Behn-Booth (DBB) model \cite{booth2017map}.  The sleep/wake neuronal populations receive input from a circadian drive (`C') via neurons in the suprachiasmatic nucleus (SCN), and from a homeostatic drive (`H').
 (c) Simulation of the DBB model for `human' parameters \cite{Dijk_2022}.
 }
 \figlab{fig:background}
 \end{figure}

Over the course of a typical night of human sleep, cycling between  NREMS and REMS occurs with an approximately 90-minute period. At the beginning of the night, the majority of the cycle is spent in NREMS, while towards the end of the night the majority of the cycle is spent in REMS. On falling asleep, usually NREMS occurs first except in neurological sleep disorders such as narcolepsy in which sleep onset REMS (SOREMS) frequently occurs \cite{Bixler_1986}. Wake typically occurs from REMS, unless sleep is forcibly curtailed, for example by an alarm clock.  A typical pattern of NREMS-REMS cycling based on data from \cite{Cajochen2024} is shown in \figref{fig:background}(a). While substantial progress has been made, which neuronal populations and processes act to regulate NREMS and REMS is still a challenging and open question (e.g. see \cite{Park_2020,LeBon_2020}).

Early mathematical models of NREMS-REMS cycling by McCarley \& Hobson \cite{McCarley_1975} considered populations of neurons that interacted in a `reciprocal interaction'.  Excitatory neurons in the pontine gigantocellular tegmental field (FTG), which fire during REMS, promote activity in the locus coeruleus (LC); neurons in the LC inhibit activity in the FTG. The resulting equations are analogous to the Lotka-Volterra predator-prey equations, with the excitatory FTG (REMS-promoting) neurons analogous to the prey and the inhibitory LC (REMS-suppressing) neurons analogous to the predators.  The McCarley-Hobson model was used to explain changes in REMS in depression \cite{Beersma_1984} and was subsequently further refined \cite{Massaquoi_1992} to allow closer correspondence with data.  The McCarley-Hobson model and subsequent adaptations describe regular cycling between NREMS and REMS but they do not, by design, include wake.

Guided by the conceptual framework set out in  \cite{Luppi_2025} neuronal models for the three vigilance states (wake, NREMS, REMS) have been developed, for example by Rempe \emph{et al.} \cite{Rempe_2010}, Diniz Behn \& Booth \cite{Behn_2010}, Kumar \emph{et al.} \cite{Kumar_2012} and Ji \emph{et al.} \cite{Ji_2025}. Each of these models considers additional neuronal populations, see for example, \figref{fig:background}(b) for the structure of the 
Dinz Behn \& Booth (DBB) model. One key difference is that some models consider the interaction of REMS-promoting (`REM-ON') and REMS-inhibiting (`REM-OFF') populations as mutually inhibitory \cite{Rempe_2010, Kumar_2012, Ji_2025} while the DBB model, like the McCarley-Hobson model, assumes reciprocal interaction. For a discussion on the differences between a mutual inhibition and a reciprocal
interaction framework for REMS modelling see \cite{Behn_2013}. In addition, different models use different approaches for modelling each neuronal population. 
For a recent review of mathematical models of NREMS-REMS see  \cite{Herice_2020}.

Diniz Behn \& Booth in particular have published a substantial body of work on the DBB model, describing the dynamics that occur on two timescales (e.g. \cite{behn2012fast, booth2017map}): a fast timescale corresponding to switching between states and a slow timescale corresponding to time taken within states. For an example simulation see \figref{fig:background}(c).  Diniz Behn \& Booth carried out a systematic bifurcation analysis of the fast subsystem using AUTO.  They found that when parameters are such that only wake and NREMS states occur, each state corresponds to the slow evolution of a solution along a folded manifold; fast switching between states occurs at tipping points, see \figref{fig:overview}(a,b), upper panels. The hysteretic structure is similar to that seen in simpler two-vigilance state (wake, sleep) models and is the result of the mutual inhibition of wake-promoting and sleep-promoting neurons \cite{Fulcher_2008,Skeldon_2014}.  

Diniz Behn \& Booth found that increasing the magnitude of the model parameter $\beta_R$ led to the introduction of REMS bouts. On further increase in magnitude of $\beta_R$ the number of REMS bouts increased (\figref{fig:overview}(a,b), lower panels). 
Intriguingly, they observed that REMS bouts can be introduced without a qualitative change in the folded manifold.  The mechanisms governing the transition to REMS and the number of REMS bouts in a night are unclear.  

Prompted by work on the comparably simpler two-process model \cite{Nakao_1997, Nakao_1998, Skeldon_2014, Bailey_2018}, Diniz Behn \& Booth constructed a circle map  to further understand the dynamics of the DBB model.  The two-process model of sleep-wake regulation can be formally written as a circle map by considering the mapping from one sleep onset to the next sleep onset.  The circle maps  derived from the two-process model can contain gaps and be nonmonotonic, with the gaps and nonmonotonicity associated with specific dynamical features of the two-process model \cite{Bailey_2018,Derks2021}.  This circle map representation shows how the dynamics of sleep-wake regulation can be understood as a forced oscillator system and explains how the same framework can capture many different patterns of sleep including monophasic sleep, polyphasic sleep and internal desynchrony \cite{Skeldon_2025}.   The higher dimensional nature of the DBB model makes construction of a circle map description more challenging.  The resulting circle maps are typically discontinuous, containing multiple gaps, non-uniqueness features, singularities and multiple features which are as yet unexplained. 

\begin{figure}[htb]
\centering \includegraphics[scale=0.8]{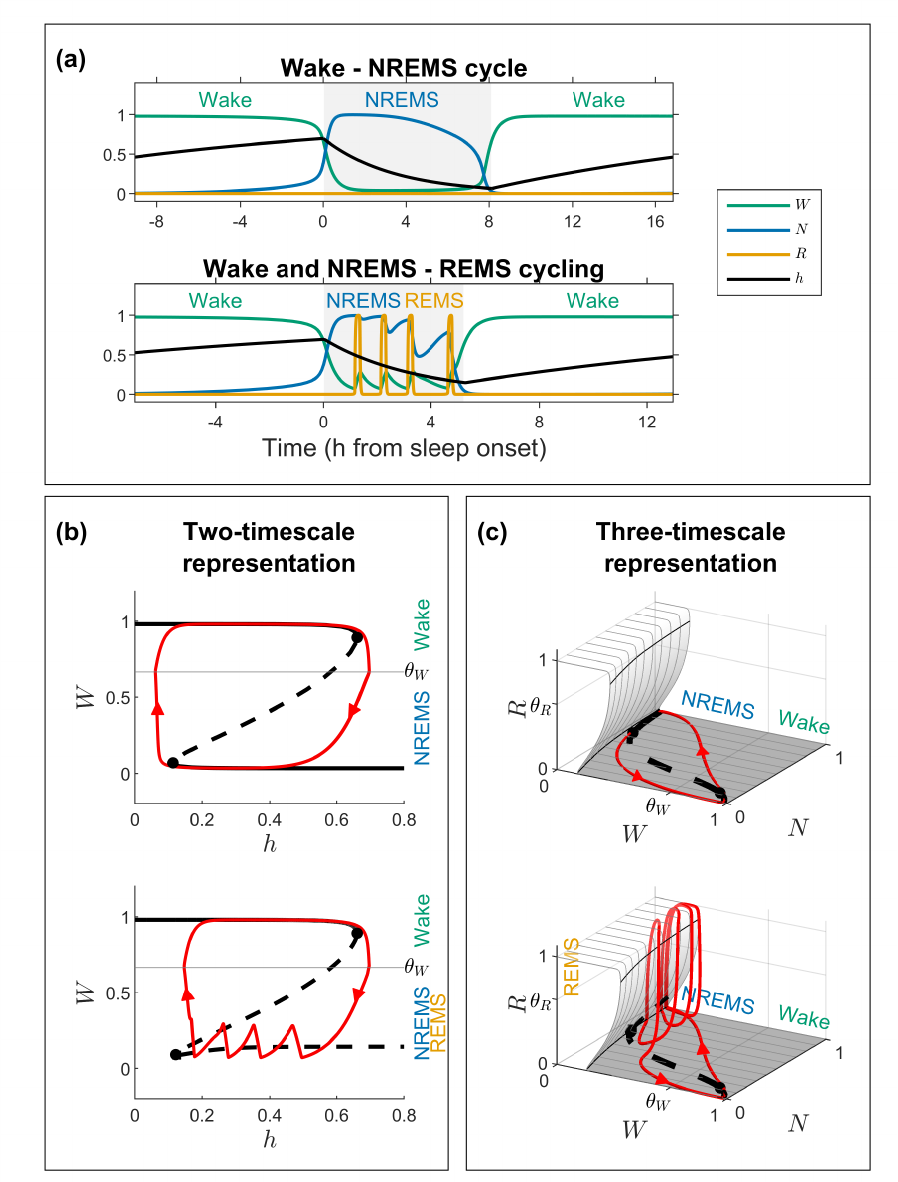} 
 \caption{{\bf Two-timescale versus three-timescale representations of the Diniz Behn \& Booth (DBB) model}.
 (a) Typical time series from integrating the 
 DBB model \cite{booth2017map} for two different
 parameter settings (where for clarity the oscillatory circadian drive has been omitted). For one parameter setting the model exhibits
 switching between wake and non-rapid eye movement sleep (NREMS, upper panel).
For the other parameter setting there is switching between wake and sleep 
and within sleep there is cycling between NREMS and rapid eye movement sleep (REMS, lower panel).
 The grey shaded region indicates periods when sleep occurs i.e. homeostatic sleep 
 pressure is decreasing. 
 (b) The typical two-timescale representation for the two timeseries shown in panel (a)
 \cite{behn2012fast}.
 (c) The three-timescale representation, as discussed in this paper. 
 }
 \figlab{fig:overview}
 \end{figure}
 
Here, we seek to address three primary questions. First, what is the mechanism by which NREMS-REMS cycles occur in the DBB model? Second,  what determines the structure of NREMS-REMS cycling within a single night including the intitation and termination of each REMS bout?  Third, can we understand how the structure of the maps of sleep onset times constructed from the DBB model relate to different dynamical features? 

Our approach is to use multiple timescale analysis using geometric singular perturbation theory (GSPT) \cite{fenichel1979geometric}. In contrast to previous analyses we show that the DBB
model may be considered as a three-timescale system rather than a two-timescale system. To highlight the key differences and help guide the subsequent narrative, a sketch of how different phenomena appear in a two- as compared to a three-timescale description is given in \figref{fig:overview}(b,c).

{The three-timescale description recognises that the REMS-promoting neuronal populations act on a faster timescale than the wake and NREMS-promoting neuronal populations. These populations act on an intermediate timescale.} A new aspect of the three-timescale description is the existence of a four-dimensional manifold (the `$R$-critical manifold') determined by the fastest timescale in the problem. For most of the time the dynamics evolve slowly near this four-dimensional $R$-critical manifold. The flow on the  $R$-critical manifold is on an intermediate or slow timescale. The intermediate timescale determines a two-dimensional manifold (referred to as the $WN$-critical manifold) within the four-dimensional $R$-critical manifold. The intermediate timescale dynamics, dictated by the $WN$-critical manifold, can be helpfully understood by a two-dimensional manifold of intermediate timescale equilibria which are present in an approximate system but not in the full system. The phenomena of equilibria having an effect on the flow even when they do not formally exist is best known in the context of critical slowing in the neighbourhood of saddle-node bifurcations and is usually termed ghost dynamics (see e.g. \cite{Strogatz_2024}). Here, we find intermediate timescale ghost dynamics in the more generalised sense recently introduced in \cite{Koch_2024}.  Finally, when the flow is near the $WN$-critical manifold, it evolves on the slowest timescale. The geometric properties of the $R$- and $WN$-critical manifolds inherent in our three-timescale decomposition enable us to determine the transition to, and structure of, NREMS-REMS cycling in the DBB model and to provide substantial further detail on the significance and meaning of the sleep onset maps. 

 The structure of the paper is as follows.  In \secref{sec:model} we introduce and re-scale the DBB model, before discussing, in \secref{sec:geometry}, the geometric structures which result from a three-timescale analysis.  In \secref{sec:dynamics} we discuss the mechanisms by which parameter changes shift the system from switching between the two states of wake and NREMS to switching between wake and NREMS-REMS cycling.  When NREMS-REMS cycling occurs, we discuss how REMS  bouts are initiated, how each REMS bout is terminated and the transition from sleep to wake.  In \secref{sec:circle} we discuss the 
 {construction of a map of sleep onset times similar to the one introduced in \cite{booth2017map}}
 and relate features in the 
 maps to geometrical and dynamical features  from our three-timescale analysis.  In \secref{sec:REMduration} we show how the duration of NREMS and REMS bouts change with parameters and how the model 
 parameters can be tuned for greater quantitative agreement with experimental data on REMS bout lengthening across a night. 
 Finally we end with a brief discussion in \secref{sec:conc}.
 
 \clearpage

 \section{Wake-NREMS-REMS model}\seclab{sec:model}
The Diniz Behn \& Booth (DBB) model considered here \cite{athanasouli2023nrem, athanasouli2022bifurcations, booth2017map} consists of five first-order non-autonomous differential equations,
\begin{subequations}\eqlab{system}
\begin{align}
    \tau_W \frac{dW}{dt} &= W_\infty(N,R,S)  -W,\eqlab{system-a}\\
    \tau_N \frac{dN}{dt} &= N_\infty(W,S,h) - N, \eqlab{system-b}\\
    \tau_R \frac{dR}{dt} &= R_\infty(W,N,R,S)  -R, \eqlab{system-c}\\
   \tau_S \frac{dS}{dt} &= S_\infty(c(t)) - S, \eqlab{system-d}\\
~\chi \tau_{hw} \frac{dh}{dt} &= \mc{H}(W-\theta_W)\cdot(h_{max}-h) 
                 - \frac{\tau_{hw}}{\tau_{hs}} \mc{H}(\theta_W- W)\cdot h. \eqlab{system-e}
\end{align}
\end{subequations}
Here, $W, N$ and $R$ represent the firing rate of wake-, NREMS- and REMS-promoting neurons respectively.
The variable $S$ represents firing of neurons in the suprachiasmatic nuclei (SCN), the 
so-called master clock of the brain and the variable $h$ represents homeostatic sleep pressure. 
A network diagram illustrating the
different neuronal populations is shown in \figref{fig:background}(b).
The switch-like response functions $W_\infty, N_\infty$ and $R_\infty$ describe the
interactions between the different neuronal populations and are given by
\begin{eqnarray*}
W_\infty(N,R,S) & = & \frac{W_{max}}{2}\ls 1+\tanh\lp \frac{
     g_{RW} C_R(R)  - g_{NW} C_N(N) + g_{SW} C_S(S) 
+\beta_W}{\alpha_W}\rp\rs, \\
N_\infty(W,S,h) & = & \frac{N_{max}}{2}\ls 1+\tanh\lp \frac{
     - g_{WN} C_W(W) - g_{SN} C_S(S)  + k_1 + k_2 h. 
}{\alpha_N}\rp\rs, \\
R_\infty(W,N,R,S) & = & \frac{R_{max}}{2}\ls 1+\tanh\lp \frac{
    - g_{WR} C_W(W)  - g_{NR} C_N(N) 
    + g_{RR} C_R(R)  
    + g_{SR} C_S(S) 
    + \beta_R
}{\alpha_R}\rp\rs, 
\end{eqnarray*}
where
$$
    C_{X}(X) = \tanh\lp \frac{X}{\gamma_{X}}\rp, \quad X = W, N, R, S.
$$
The firing rate response function of the SCN neurons is given by
\begin{eqnarray}
S_\infty(c) & = & \frac{S_{max}}{2}\ls 1+\tanh\lp \frac{c+\beta_S}{\alpha_S}\rp\rs, \eqlab{Sinf}
\end{eqnarray}
where $c=c(t)$ represents intrinsic circadian rhythmicity within the SCN.
Early versions of the DBB model (e.g. \cite{behn2012fast}) did not include circadian rhythmicity. 
Later versions,
 \cite{booth2017map,athanasouli2023nrem},
modelled $c(t)$,   using 
 the approximately sinusoidal output of a van der Pol oscillator, 
 driven by an external environmental light-dark cycle.   
 For simplicity, we instead use the circadian drive as 
 defined in \cite{athanasouli2022bifurcations}, i.e. 
\begin{align*}
    c(t) = \cos(\omega (t-\phi)).
\end{align*}
Replacing the van der Pol oscillator with a sinusoid
has implications for the predictions of timing relative to the 24-hour day but 
does not change the dynamical structure. We will return to this point in the discussion.

\begin{remark}
We have simplified the notation used in the standard DBB model for
mathematical convenience and to reduce the number of subscripts. For example, we have defined the firing rate of wake-promoting neurons
as $W$ instead of $f_W$. The coupling coefficient that describes
the strength of the coupling from the REMS population to the wake
population we have written as $g_{RW}$ instead of $g_{ACh,W}$. (The
more physiologically-based notation of the DBB model uses the 
name of the neurotransmitter involved, here acetylcholine, 
rather than the population the signal comes from).
\end{remark}

Classification of solutions as wake, NREMS or REMS depends on the firing rates of the neuronal variables. In \cite{booth2017map}, wake is defined as $W> \theta_W$, 
sleep is defined as $W \leq \theta_W$. 
Sleep is categorised as NREMS 
if $R< \theta_R$ and REMS if $R\geq \theta_R$.  
A simulation of the model for default parameters in a NREMS-REMS cycling regime
is shown in \figref{fig:background}(c).

\subsection{Scaled system}
To reduce the number of parameters and draw out the different timescales,
we re-scale equations \eqref{system-a}-\eqref{system-e} using the following definitions
\begin{gather}
    \hat{\tau}_W = \frac{\tau_W}{\chi\tau_{hw}}, \quad 
    \hat{\tau}_N = \frac{\tau_N}{\chi\tau_{hw}}, \quad
    \hat{\tau}_R = \frac{\tau_R}{\chi\tau_{hw}}, \quad
    \hat{\tau}_S = \frac{\tau_S}{\chi\tau_{hw}}, \quad
\end{gather}
and 
\begin{gather} 
\hat{W} = \frac{W}{W_{max}}, 
\quad \hat{N} = \frac{N}{N_{max}}, 
\quad \hat{R} = \frac{R}{R_{max}}, 
\quad \hat{h} = \frac{h}{h_{max}},
\quad \hat{S} = \frac{S}{S_{max}},
\quad \hat{t} = \frac{t}{\chi \tau_{hw}},
\end{gather}
with $\hat\gamma_X = {\gamma_X}/X_{max}, 
\hat \theta_W=\theta_W/W_{max}$.

We also scale all the coupling constants $g_{ij}$, the 
$\beta_i$ and the $k_{1,2}$ 
in order to eliminate the $\alpha_i$ parameters.
Dropping hats gives
\begin{subequations}\eqlab{system-5d}
\begin{align}
    {\tau}_W \frac{dW}{dt} &= W_\infty(N,R, {S})  - W, \eqlab{system-a_new}\\
    {\tau}_N \frac{dN}{dt} &= N_\infty(W, {S},h) - N, \eqlab{system-b_new}\\
    \tau_R \frac{dR}{dt} &= R_\infty(W,N,R, {S})  - R, \eqlab{system-c_new}\\
    \tau_S \frac{dS}{dt} &= S_\infty(c)  - S, \eqlab{system-d_new}\\
    \frac{dh}{dt} &= \mc{H}(W-\theta_W)\cdot(1 - h) 
                 - \frac{\tau_{hw}}{\tau_{hs}} \mc{H}(\theta_W- W)\cdot 
                 h  \eqlab{system-e_new},\\
    c(t) & = A \cos \lp \omega \lp t - \phi\rp \rp, \eqlab{ct}
\end{align}
\end{subequations}
where now
\begin{eqnarray*}
W_\infty(N,R, {S}) & = & 
\frac{1}{2}
 + \frac{1}{2}
\tanh\lp 
     g_{RW} C_R(R)  - g_{NW} C_N(N) { + g_{SW} C_S(S) }
+ \beta_W\rp, \\
N_\infty(W, {S} ,h) & = & 
\frac{1}{2}
 + \frac{1}{2}
\tanh\lp 
     - g_{WN} C_W(W)  {- g_{SN} C_S(S)} + k_1 + k_2 h 
\rp, \\
R_\infty(W,N,R, {S}) & = & 
\frac{1}{2}
 + \frac{1}{2}
\tanh\lp 
    - g_{WR} C_W(W)  - g_{NR} C_N(N) + 
    g_{RR} C_R(R)  {+ g_{SR} C_S(S)}
    + \beta_R
\rp, 
\end{eqnarray*}
with
\begin{eqnarray}
    C_{X}(X) & = & \tanh\lp \frac{X}{\gamma_{X}}\rp, \quad X = W, N, R, S \\
S_\infty(c) & = & \frac{1}{2} + \frac{1}{2}\tanh\lp  c+\beta_S\rp. \eqlab{SinfScaled}
\end{eqnarray}
For default parameters we take the circadian parameters as in \cite{athanasouli2022bifurcations} 
and all other parameters are the same as those given in \cite{booth2017map}. 
Both original and scaled values for all parameters are given in 
Supplementary Tables S1 and 
S2.

In scaled coordinates, the wake/sleep threshold is $\theta_W=0.6667$.  The REMS threshold is 
$\theta_R = 0.6$.
Observing that
\begin{align}
 \tau_{hw}=1, \quad
\tau_W = 0.0243, \quad \tau_N = 0.0106, \quad \tau_R = 0.0011, \quad \tau_S = 0.00053, \eqlab{taus}
\end{align}
we see that the rescaling draws out the different timescales. 
Due to the relative `smallness' of the $\tau$-parameters (cf. eq. \eqref{taus}), system \eqref{system-5d} is characterized by the presence of multiple timescales. We consider a three-timescale separation, 
grouping $\tau_R$ and $\tau_S$ as the fastest timescale, $\tau_W$ and $\tau_N$ on the intermediate
timescale and $\tau_h$ on the slowest timescale. We note that 
the circadian drive $c(t)$ also evolves on the slowest timescale. 

\begin{remark}\quad\vspace*{-2ex}
\begin{enumerate}
\item The parameter values for other versions of the model 
(e.g. \cite{behn2012fast}) differ slightly from those in 
\cite{booth2017map}) but the relative sizes of the 
$\tau$-parameters are similar.
\item With the scaling, physiological ranges for all dependent variables (apart from $c$) are $(0,1)$. The functions $W_\infty$, $N_\infty$, $R_\infty$ and $S_\infty$ take values between 0 and 1. Hence on the boundaries of the $W$-$N$-$R$-$S$ unit 4-cube, the vector field is pointing inwards. Thus a solution starting in the unit 4-cube will stay in the unit 4-cube and the dependent neuronal variables $W$, $N$, $R$, and $S$ will stay within their physiological range.
\item With the scaling, one `scaled day' (i.e. one circadian cycle) is equivalent to $2\pi/\omega \approx 1.52$ days.
\end{enumerate}
\end{remark}

Next, we write equations \eqref{system-5d} in the standard form for GSPT 
\cite{cardin2017fenichel, fenichel1979geometric, kaklamanos2022bifurcations, wechselberger2020geometric} by using the scalings
\begin{align} 
\varepsilon_R := \frac{\tau_R}{\tau_W}, \quad \tau_N :=  \frac{\tau_W}{c_1} = \frac{\tau_W}{2.5}, \quad \tau_S := \frac{\tau_R}{c_2} = \frac{\tau_R}{2},
\end{align}
to give:
\begin{subequations}\eqlab{three-ts-slow}
\begin{align}
     \tau_W\frac{dW}{dt} &= W_\infty(R,N, {S})  - W, \\
    \tau_W\frac{dN}{dt} &= c_1 \cdot \lp N_\infty(W, {S},h) - N \rp, \\
    \varepsilon_R\tau_W\frac{dR}{dt} &= R_\infty(W,N,R, {S})  - R, \\
    \varepsilon_R\tau_W\frac{dS}{dt} & = c_2 \cdot \lp S_\infty(c)-S \rp, \\
    \frac{dh}{dt} &= \mc{H}(W-\theta_W)\cdot(1 - h) 
                 - \frac{\tau_{hw}}{\tau_{hs}} \mc{H}(\theta_W- W)\cdot 
                 h ,\\
    c(t) & = A \cos \lp \omega \lp t - \phi\rp \rp. 
\end{align}
\end{subequations}
With the values in Supplementary Table
S1, 
$\varepsilon_R=4.53\times 10^{-2}$ and $\tau_W=2.43\times 10^{-2}$.
The variables $R$ and $S$ will be referred to as the fast variables, the variables $W$ and $N$ will be referred to as the intermediate variables, and the variables $h$ and $c$ will be referred to as the slow variables. In particular, system \eqref{three-ts-slow} is expressed in the \textit{slow formulation} of GSPT, and $t$ is referred to as the \textit{slow time}. 

Introducing the intermediate time-variable $\tilde{t} = t / \tau_W$, we obtain the \textit{intermediate formulation} of the system:
\begin{subequations}\eqlab{three-ts-inter}
\begin{align}
     \frac{dW}{d\tilde{t}} &= W_\infty(N,R, {S})  - W, \\
    \frac{dN}{d\tilde{t}} &= c_1 \cdot \lp N_\infty(W, {S},h) - N \rp,\\
    \varepsilon_R\frac{dR}{d\tilde{t}} &= R_\infty(W,N,R, {S})  - R, \\
    \varepsilon_R \frac{dS}{d\tilde{t}} &= c_2 \cdot \lp S_\infty(c)
    - S \rp, \\
    \frac{dh}{d\tilde{t}} &= \tau_W\lp \mc{H}(W-\theta_W)\cdot(1 - h) 
                 - \frac{\tau_{hw}}{\tau_{hs}} \mc{H}(\theta_W- W)\cdot 
                 h \rp, \\
    c(\tilde t) & = A \cos \lp \omega \lp \tau_W \tilde t - \phi\rp \rp,
\end{align}
\end{subequations}
and, finally, introducing the fast time-variable $\sigma = t /( \varepsilon_R \tau_W) = \tilde{t}/\varepsilon_R$, we obtain the \textit{fast formulation} of the system:
\begin{subequations}\eqlab{three-ts-fast}
\begin{align}
     \frac{dW}{d\sigma} &=\varepsilon_R \lp W_\infty(R,N, {S})  - W \rp, \\
    \frac{dN}{d\sigma} &= \varepsilon_R\cdot c_1\cdot\lp N_\infty(W, {S},h) - N \rp,\\
    \frac{dR}{d\sigma} &= R_\infty(W,N,R, {S})  - R, \\
    \frac{dS}{d\sigma} &= c_2 \cdot \lp S_\infty(c)
    - S \rp, \\ 
    \frac{dh}{d\sigma} &= \varepsilon_R\tau_W\lp \mc{H}(W-\theta_W)\cdot(1 - h) 
                 - \frac{\tau_{hw}}{\tau_{hs}} \mc{H}(\theta_W- W)\cdot 
                 h \rp, \\
     c(\sigma) & = A \cos \lp \omega \lp \varepsilon_R\tau_W\sigma - \phi\rp \rp. 
\end{align}
\end{subequations}

The main idea of GSPT is that the dynamics of the original equations \eqref{system-5d}
can be viewed as perturbations from the singular limits of 
systems \eqref{three-ts-slow}-\eqref{three-ts-fast}, where 
one of the small parameters $\varepsilon_R$ or $\tau_w$ is set to zero, or both small parameters $\varepsilon_R$ and $\tau_w$ are set to zero. In \secref{sec:geometry} we consider such singular limits and we uncover geometric structures associated to these limits, before discussing the dynamics on these geometric structures and how they the dynamics of the original equations \eqref{system-5d} in \secref{sec:dynamics}. 

\section{Singular geometry}\seclab{sec:geometry}
\subsection{The fast timescale: the $R$-critical manifold ($\varepsilon_R=0,\tau_W\ne0$)}
Setting $\varepsilon_R =0$ in the fast formulation \eqref{three-ts-fast} gives a first \textit{layer problem}
\begin{subequations}\eqlab{three-ts-layer} of the form
\begin{align}
     \frac{dW}{d\sigma} &= 0, \\
    \frac{dN}{d\sigma} &=  0,\\
    \frac{dR}{d\sigma} &= R_\infty(W,N,R, {S})  - R, \eqlab{three-ts-layer-R}\\
    \frac{dS}{d\sigma} &= c_2 \lp S_\infty(c)
    -S \rp, \eqlab{three-ts-layer-S}\\
    \frac{dh}{d\sigma} &= 0,\\
     c(\sigma) & = A \cos \lp -\omega\phi\rp, 
\end{align}
\end{subequations}
and setting $\varepsilon_R =0$ in \eqref{three-ts-inter}
gives a first \textit{reduced problem} of the form 
\begin{subequations}\eqlab{three-ts-reduced} 
\begin{align}
     \frac{dW}{d\tilde{t}} &= W_\infty(N,R, {S})  - W, \\
    \frac{dN}{d\tilde{t}} &= c_1 \cdot \lp N_\infty(W, {S},h) - N \rp,\\
    0 &= R_\infty(W,N,R, {S})  - R, \\
    0 &= c_2 \cdot \lp S_\infty(c) - S \rp, \\
    \frac{dh}{d\tilde{t}} &= \tau_W\lp \mc{H}(W-\theta_W)\cdot(1 - h) 
                 - \frac{\tau_{hw}}{\tau_{hs}} \mc{H}(\theta_W- W)\cdot 
                 h \rp, \\
     c(\tilde{t}) & = A \cos \lp \omega \lp \tau_W \tilde{t} - \phi\rp \rp. 
\end{align}
\end{subequations}

The set of equilibria of the layer problem eq. \eqref{three-ts-layer} defines the $R$-critical manifold
\begin{align}
    \mc{M}_R = \lb (W, N, R, S, h,c) \in \mb{R}^6 \ \lvert \ R = R_\infty(W, N, R, S)\quad S={S}_\infty(c) \rb. \eqlab{Rcrit}    
\end{align}
Note that the $R$ and $S$ values in $\mc{M}_R$ do not depend on the homeostatic sleep drive $h$.
\begin{remark}
\quad\vspace*{-2ex}

\begin{enumerate}
\item We follow and slightly modify the convention proposed in \cite{cardin2017fenichel}. That is, in our notation, instead of enumerating the critical manifolds across timescales, we use the letters of the variables whose nullclines define the corresponding critical manifold. Namely, we write `$R$-critical manifold' instead of writing `1-critical manifold' or alternatively refering to `critical manifolds' and calling the manifolds on different singular levels `supercritical' or `superslow'. See also \remref{supercritical} below)
\cite{cardin2017fenichel, fenichel1979geometric}. 
We note that we did not name the 
$R$-critical manifold the  $RS$-critical manifold since the dynamics of the SCN-related variable $S$ only depend on the external circadian drive $c$. So although $S$ influences the other neuronal population it is not influenced by them. 
\item The $R$-critical manifold is a four-dimensional manifold in the six-dimensional $W,N,R,S,h,c$-space. In this manifold, $S$ is determined by the slow circadian drive $c$. 
    \end{enumerate}
    \remlab{critical}
\end{remark}

The manifold $\mc{M}_R$  is shown in  \figref{Rmanifold}(a).
The manifold $\mc{M}_R$ is normally hyperbolic along the set where the Jacobian matrix of the system \{\eqref{three-ts-layer-R}, \eqref{three-ts-layer-S}\} 
has no eigenvalues with real part equal to zero. This matrix has one eigenvalue given by $\lambda_1 = \frac{\partial R_\infty}{\partial R}(W,N,R,S
) - 1$, and one negative eigenvalue $\lambda_2 = -c_2$ (as $c_2 >0$). Hence, $\mathcal{M}_R$ is 
normally hyperbolic on
\begin{align*}
    \mc{S}_R = \lb (W, N, R, S, h,c) \in \mc{M}_R \ \Big\lvert \ \frac{\partial R_\infty}{\partial R}(W,N,R,S
    ) - 1 \neq 0 \rb.
\end{align*}
It ceases to be normally hyperbolic on
\begin{align*}
    \mc{F}_R = \lb (W, N, R, S, h,c) \in \mc{M}_R \ \Big\lvert \ \frac{\partial R_\infty}{\partial R}(W,N,R,S
    ) - 1 = 0 \rb.
\end{align*}
For typical values of the parameters as used in \cite{behn2012fast,booth2017map}, 
the fold set  $\mc{F}_R$ exists and 
consists of two disjoint curves, $\mathcal{F}_R^\pm$, with coordinates $(W_f^{\pm},N_f^{\pm},R_f^{\pm},S_f^\pm)$ satisfying
\begin{equation}
R_f^{\pm} (1-R_f^{\pm}) \sech^2 \left ( \frac{R_f^{\pm}}{\gamma_R} \right )=  \frac{\gamma_R}{2 g_{RR}},
\label{eq:fold_eq1}
\end{equation}
\begin{equation}
\tanh \left( \frac{W_f^{\pm}}{\gamma_W} \right) = 
-\frac{1}{g_{WR}} \left \{ 
\frac{1}{2} \ln \left ( \frac{R_f^{\pm}}{1 -R_f^{\pm}} \right ) + 
g_{NR} \tanh \frac{N_f^{\pm}}{\gamma_N} 
- g_{RR} \tanh \frac{R_f^{\pm}}{\gamma_R} - g_{SR} \tanh \frac{{S}_f^\pm}{\gamma_S}- \beta_R \right \}, 
\label{eq:fold_eq2}
\end{equation}
where $N_f^\pm \in (0,1)$ and $S_f^\pm=S_\infty(c)$.

For the default parameter values given in Supplementary Table S1,
equation \eqref{fold_eq1}gives $R_f^-=0.0115$ and $R_f^+=0.8834$. 
Based on equation \eqref{fold_eq2}, 
it is natural to parametrise the fold set with either $W_f^\pm$ or $N_f^\pm$.
As $g_{WR}=80$ while $g_{NR}=10$, we choose $N_f^\pm$ since the $W_f^\pm$-values change slowly over a limited range while $N_f^\pm$ varies between 0 and 1. 

The fold curves $\mathcal{F}_R^\pm$ divide the normally hyperbolic subset of the manifold into attracting and repelling parts, $\mc{S}_R = \mc{S}_R^a \cup \mc{S}_R^r$, where, correspondingly
\begin{align*}
    \mc{S}_R^a &= \lb (W, N, R, S, h,c) \in \mc{S}_R \ \Big\lvert \ \frac{\partial R_\infty}{\partial R}(W,N,R,S) - 1 < 0 \rb,
    \\
    \mc{S}_R^r &= \lb (W, N, R, S, h,c) \in \mc{S}_R \ \Big\lvert \ \frac{\partial R_\infty}{\partial R}(W,N,R,S) - 1 > 0 \rb.
\end{align*}
Finally, the attracting portion $\mc{S}_R^a$ can be further decomposed into two sheets $\mc{S}_R^a = \mc{S}_R^+ \cup \mc{S}_R^-$, where:
\begin{align*}
    \mc{S}_R^+ = \lb (W, N, R, S, h,c) \in \mc{S}_R^a \ \Big\lvert \ R > R_f^+ \rb,
    \quad
    \mc{S}_R^- = \lb (W, N, R, S, h,c) \in \mc{S}_R^a \ \Big\lvert \ R < R_f^- \rb,
\end{align*}
see \figref{Rmanifold}.  For the default parameters, away from the fold curves, $\mathcal{S}_R^+$ has $R\approx1$ and $\mathcal{S}_R^-$ has $R\approx0$.  The threshold conditions defining the states of wake, NREMS and REMS mean that 
$\mc{S}_R^+$ is associated with REMS and $\mc{S}_R^-$ is associated with NREMS 
and wake.

The position of the $R$-critical manifold is dependent on the circadian drive.  As can be seen from equation \eqref{fold_eq2}, 
for fixed  $N\in(0,1)$, 
an increase in $S_\infty(c)$ leads to an increase in the value of $W_f^\pm$.
Thus the effect of an increase in $c$ is to translate the position of the fold curves $\mc{F}_R^\pm$ to larger $W$ values and hence shift the position of the entire $R$-critical  manifold to larger $W$ values (see \figref{Rmanifold}(b)).  Consequently, as $c$ oscillates on the interval $[-A,A]$ over the course of a day, there is a slow oscillation in the $R$-critical manifold along the $W$-axis.

In earlier versions of the DBB model that did not include a circadian variable \cite{behn2012fast}, the parameter $\beta_R$ was used as a bifurcation parameter.    As $\beta_R$ is varied, solutions show a variety of NREMS-REMS cycling patterns.  We consider variation of $\beta_R$ in this paper, and note that the effect of $\beta_R$ on the $R$-critical manifold is similar to the effect of $c$: changes in $\beta_R$ translate the $R$-critical manifold along the $W$-axis.  
To be precise, it is the value of $\beta_R+g_{SR} \tanh \left(\frac{{S}_\infty(c)}{\gamma_S}\right)$ that determines the position of the $R$-critical manifold.

\begin{figure}[ht!] 
		\centering
	\includegraphics[scale=0.8,trim={0 0 0 0.5cm},clip]{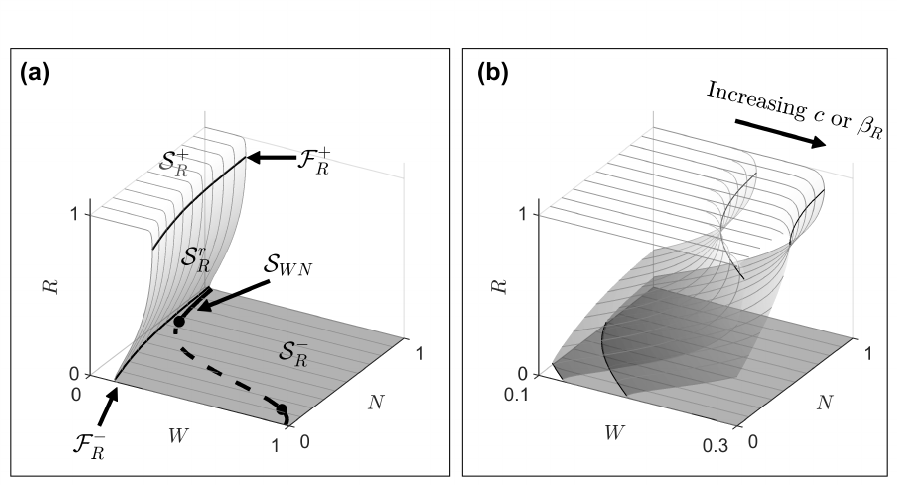}
	\caption{{\bf The $R$-critical manifold}. (a) The $R$-critical manifold, $\mathcal{M_R}$, see \eqref{Rcrit},
    with its various subsets labelled. For later reference, 
    also shown is the `Z'-shaped piece, $\mathcal{S}_{WN}$, of the  
    $WN$-critical manifold.
    (b) Dependence of the position of the $R$-critical manifold on $\beta_R$ or $c$. 
    }
    \figlab{Rmanifold}
\end{figure}

\subsection{The intermediate timescale: the $WN$-critical manifold ($\varepsilon_R,\tau_W=0$)}

Restricting to the reduced flow of the differential-algebraic system \eqref{three-ts-reduced}, we obtain a two-timescale system on the $R$-critical manifold, where $W$ and $N$ are the intermediate variables, and $h$ and $c$ are the slow variables. Specifically, setting $\tau_W = 0$ in system \eqref{three-ts-reduced} we obtain a second layer problem of the form
\begin{subequations}\eqlab{three-ts-layer-2}
\begin{align}
     \frac{dW}{d\tilde{t}} &= W_\infty(N,R, {S})  - W, \eqlab{three-ts-layer-2-a}\\
    \frac{dN}{d\tilde{t}} &= c_1 \cdot \lp N_\infty(W, {S},h) - N \rp, \eqlab{three-ts-layer-2-b}\\
    0 &= R_\infty(W,N,R, {S})  - R, \eqlab{three-ts-layer-2-c}\\
    0 &= c_2 \cdot \lp S_\infty(c)-S \rp, \\
    \frac{dh}{d\tilde{t}} &= 0,\\
     c(\tilde t) & = A \cos \lp \omega \lp - \phi\rp \rp, 
\end{align}
\end{subequations}
and setting $\tau_W = 0$ in system \eqref{three-ts-slow} gives a second reduced problem of the form
\begin{subequations}\eqlab{slow-flow}
\begin{align}
    0 &= W_\infty(N,R,S)  -W, \\
    0 &= c_1 \cdot \lp N_\infty(W,S,h) - N \rp, \\
    0 &= R_\infty(W,N,R,S)  -R, \\
    0 &= c_2 \cdot \lp S_\infty(c(t)) - S \rp, \\
    \frac{dh}{dt} &= \mc{H}(W-\theta_W)\cdot(1 - h) 
                 - \frac{\tau_{hw}}{\tau_{hs}} \mc{H}(\theta_W- W)\cdot h,\\
     c(t) & = A \cos \lp \omega \lp t - \phi\rp \rp. 
\end{align}
\end{subequations}

The $WN$-critical manifold is defined by the equilibria of the layer problem \eqref{three-ts-layer-2} as
\begin{align*}
    \mc{M}_{WN} = \lb (W, N, R, S, h,c) \in \mc{S}_R \ \lvert \ W = W_\infty(N, \overline R_\infty, \overline{S}_\infty), \ N = N_\infty(W, \overline{S}_\infty, h) \rb,
\end{align*}
where $\overline S_\infty = S_\infty(c)$ and $\overline R_\infty = \overline R_\infty(W,N,c)$ satisfies $R_\infty(W,N,\overline{R}_\infty,S_\infty(c))-\overline{R}_\infty =0$.

\begin{remark}
    Following \remref{critical}, we call the critical manifold on this singular level the `$WN$-critical manifold' and not the `2-critical manifold' or  `supercritical manifold'
    \cite{cardin2017fenichel, fenichel1979geometric,kaklamanos2022bifurcations,letson2017analysis}. 
    \remlab{supercritical}
\end{remark}
The $WN$-critical manifold is normally hyperbolic on
\begin{align*}
\mc{S}_{WN}
=
\lb
(W,N,R,S,h,c)\in\mc{M}_{WN}
\ \lvert\
\begin{aligned}[t]
&\lp
    \det\lp\tn{DF}(W,N;h,c)\rp \neq 0
    \ \text{and}\
    \tn{tr}\lp\tn{DF}(W,N;h,c)\rp \neq 0
\rp
\\
&\quad\text{or}\quad
\det\lp\tn{DF}(W,N;h,c)\rp < 0
\end{aligned}
\rb
\end{align*}
and loses normal hyperbolicity at
\begin{align*}
\mc{F}_{WN}
=
\lb
(W,N,R,S,h,c)\in\mc{M}_{WN}
\ \lvert\
\begin{aligned}[t]
&\det\lp\tn{DF}(W,N;h,c)\rp = 0
\\
&\text{or}\quad
\lp
    \tn{tr}\lp\tn{DF}(W,N;h,c)\rp = 0,
    \quad
    \det\lp\tn{DF}(W,N;h,c)\rp > 0
\rp
\end{aligned}
\rb, 
\end{align*}
where 
$\tn{DF}(W, N; h, c)$ is the Jacobian matrix of the righthand side of \{\eqref{three-ts-layer-2-a}, \eqref{three-ts-layer-2-b}\}, i.e.
\begin{align*}
 \tn{DF}(W, N; h ,c ) = \begin{pmatrix}
 -1+\dfrac{d W_\infty}{d W}(N,\overline R_\infty,\overline S_\infty) & \dfrac{d W_\infty}{d N}(N,\overline R_\infty, \overline S_\infty) \\[2ex]
        c_1\dfrac{\partial N_\infty}{\partial W}(W, \overline S_\infty, h) & - c_1  \end{pmatrix}.
\end{align*}
Typically, the $WN$-critical manifold appears as `Z'- or `S'-shaped surface in the $h,c,W$- or $h,c,N$-subspace.  \figref{fig:c_on_WNmanifold} illustrates the $WN$-critical manifold for three values of $\beta_R$.  For some intermediate values of $\beta_R$,
the $WN$-critical manifold becomes more complicated. As $c \to -A$, the fixed-$c$ slice through the $WN$-critical manifold
consists of two disconnected curves, one `Z'-shaped and another `C'-shaped (see \figref{fig:c_on_WNmanifold}(a) and 
Supplementary Fig.~S1. 
These disconnected pieces become clearer when plotted in the $W,N,R$-subspace (\figref{fig:c_on_WNmanifold}(b)).  
As we will see in \secref{sec:circle}, the existence of the `C'-shaped piece underlies the appearance of continuous branches with changing REMS bout numbers in the sleep onset map.

\begin{figure}[h!]
    \centering
    \includegraphics[scale = 0.8]{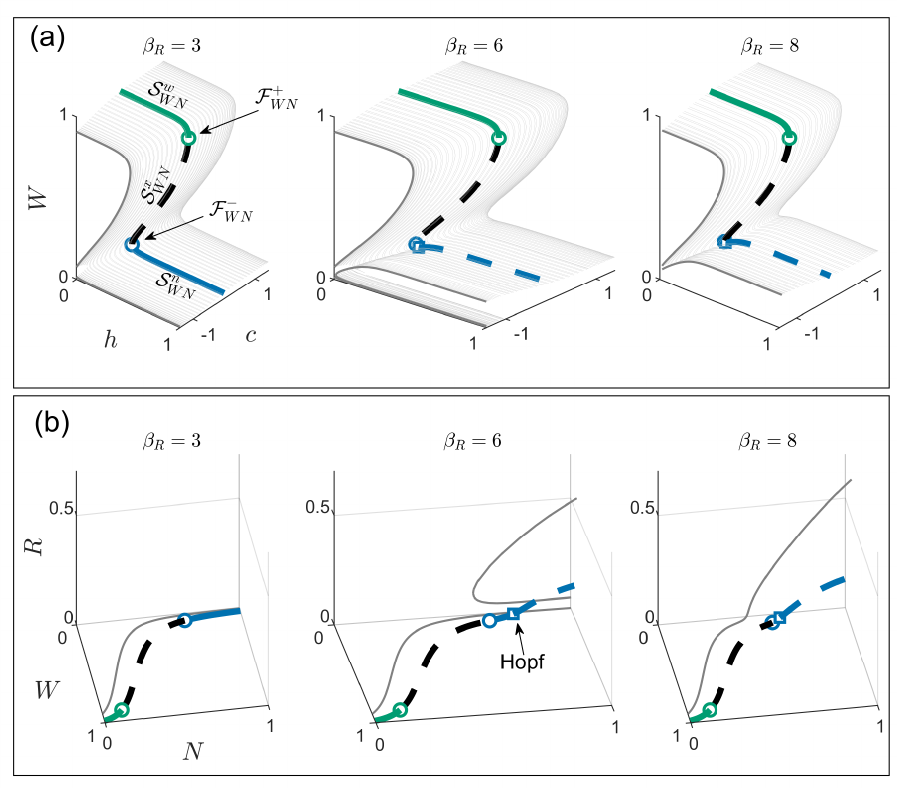}
    \caption{
    \textbf{Geometry of the $WN$-critical manifold as $c$ varies across a circadian cycle ($c\in[-A,A]$), for $\beta_R=3$ (left), $\beta_R=6$ (middle), and $\beta_R=8$ (right).}  (a) The $WN$-critical manifold in the $(h,c,W)$-subspace.  (b) Two `slices' through the $WN$-critical manifold (at $c=-A,0$) plotted in the $(W,N,R)$-subspace.  In all panels, 
    the slices at $c=0$ through the $WN$-critical manifold are labelled and colour-coded.  Square markers indicate Hopf bifurcations for $\beta_R=6,8$, see \secref{sec:dynamics} for details.}
    \figlab{fig:c_on_WNmanifold}
\end{figure}

As the structure of the $WN$-critical manifold depends acutely on 
the choice of $\beta_R$, it is difficult to provide precise statements about the geometry of its attracting, repelling and fold subsets that hold for general $c$ and $\beta_R$. However, from our observations, 
%
for all $\beta_R$ there is an interval $[-c_0(\beta_R),A]$ such that for $c\in [-c_0,A]$ the $WN$-critical manifold has a `Z'-shape (for most $\beta_R$ values, $c_0=A$). 

\subsubsection{The `Z'-shaped $WN$-critical manifold}
Under the assumption that $c\in [-c_0(\beta_R),A]$, 
the fold set $\mc{F}_{WN}$ consists of two disjoint curves that can be parametrized with $c$, with coordinates $(W_{b}^{\pm},N_{b}^{\pm},R_{b}^{\pm},S_\infty(c),h_b^\pm,c)$ satisfying
\begin{subequations}\eqlab{WNfold}
\begin{align}
\frac{1}{2} \ln \left(\frac{W_b^{\pm}}{1-W_b^{\pm}}\right) &= g_{RW} \tanh \frac{R_b^{\pm}}{\gamma_R}-g_{NW} \tanh \frac{N_b^{\pm}}{\gamma_N}+g_{SW}\tanh \frac{{S}_\infty(c)}{\gamma_S}+\beta_W, \\
\frac{1}{2} \ln \left(\frac{N_b^{\pm}}{1-N_b^{\pm}}\right) &= -g_{WN} \tanh \frac{W_b^{\pm}}{\gamma_W}-g_{SN} \tanh \frac{{S}_\infty(c)}{\gamma_S}+k_1 + k_2 h_b^\pm, \\
\frac{1}{2} \ln \left(\frac{R_b^{\pm}}{1-R_b^{\pm}}\right) &= -g_{WR} \tanh \frac{W_b^{\pm}}{\gamma_W}-g_{NR} \tanh \frac{N_b^{\pm}}{\gamma_N}+g_{RR}\tanh \frac{R_b^{\pm}}{\gamma_R}+g_{SR}\tanh \frac{{S}_\infty(c)}{\gamma_S}+\beta_R,
\end{align}
\end{subequations}
and the non-hyperbolicity condition
\begin{align} \eqlab{WNfold_nonhyp}
    \det\lp\tn{DF}(W,N;h,c)\rp = 0\quad \text{or}\quad
\lp
    \tn{tr}\lp\tn{DF}(W,N;h,c)\rp = 0,
    \quad
    \det\lp\tn{DF}(W,N;h,c)\rp > 0
\rp
\end{align}
Here we have chosen the convention that $W_b^- < W_b^+$. From our observations, this implies that $N_b^- > N_b^+$.

It is convenient to decompose $\mc{S}_{WN}$ into three subsets:
\begin{align*}
    \mc{S}_{WN}^w &= \lb (W, N, R, S, h,c) \in \mc{S}_{WN} \ \Big\lvert \ W > W_b^+, N < N_b^+ \rb,
    \\
    \mc{S}_{WN}^n &= \lb (W, N, R, S, h,c) \in \mc{S}_{WN} \ \Big\lvert \ N > N_b^-, W < W_b^- \rb, \\
    \mc{S}_{WN}^x &= \lb (W, N, R, S, h,c) \in \mc{S}_{WN} \ \Big\lvert \ W_b^- < W < W_b^+, N_b^+ < N < N_b^- \rb.
\end{align*}

The manifold $\mc{S}_{WN}^w$ occurs for high values of $W$ ($W\simeq 1$) and low values of $N$ ($N\simeq 0$) and so will be referred to as the `wake' manifold. The manifold $\mc{S}_{WN}^n$ occurs for low values of $W$ ($W\simeq 0$) and high values of $N$ ($N\simeq 1$) and so will be referred to as the `NREMS' manifold. The manifold $\mc{S}_{WN}^x$ connects the wake and the NREMS manifolds and will be referred to as the `saddle' manifold.  

From our observations, the wake manifold $\mc{S}_{WN}^w$ and fold curve $\mc{F}_{WN}^+$ can be extended to all $c\in[-A,A]$ for any $\beta_R$.

\subsubsection{Interaction with the fold set $\mathcal{F}_R^\pm$}{\seclab{sec:WN-interaction-Rfold}}
For some parameter values, the $WN$-critical manifold is 
near $\mathcal{F}_R^\pm$ and the separation between the fast and intermediate 
timescales breaks down.  In this region
\begin{subequations}\eqlab{three-ts-fast-h-0}
\begin{align}
     \frac{dW}{d\tilde{t}} &= W_\infty(R,N, {S})  - W , \\
    \frac{dN}{d\tilde{t}} &= c_1\cdot\lp N_\infty(W, {S},h) - N \rp,\\
    \frac{dR}{d\tilde{t}} &= \lp R_\infty(W,N,R, {S})  - R \rp /\varepsilon_R , \\
    \frac{dS}{d\tilde{t}} &=c_2 \cdot \lp S_\infty(c)  - S \rp /\varepsilon_R, \\ 
    \frac{dh}{d\tilde{t}} &= 0,\\
    c(\tilde{t}) & = A \cos \lp \omega \phi \rp, 
\end{align}
\end{subequations}
more accurately describes the behaviour of the $WN$-critical manifold,  equivalent to System \eqref{three-ts-inter} with $\tau_w=0, \varepsilon_R\ne 0$.  

The values of $(h,c,\beta_R)$ for which the $WN$-critical manifold intersects with $\mathcal{F}_R^\pm$ can be found by solving for the equilibria of \eqref{three-ts-fast-h-0} subject to $R$ satisfying the fold equation \eqref{fold_eq1}.  For $A=0$ and the other parameters at default values, the smallest $\beta_R$ values for which intersections 
between the $WN$-critical manifold and $\mathcal{F}_R^+$ and $\mathcal{F}_R^-$ 
can occur are $\beta_R=$ $\beta_R^* \approx 4.4501 $ and $\beta_R\approx 33.7922$ respectively.  
Thus, over the range of $\beta_R$ values we consider (e.g. $\beta_R<10$, comparable with the range used elsewhere \cite{behn2012fast}), the $WN$-critical manifold lies either completely on $\mathcal{S}_R^-$ (if $\beta_R$ < $\beta_R^*$), or crosses (via its NREMS manifold) onto the repelling $\mathcal{S}_R^r$.  

Overall, we find the wake manifold of the $WN$-critical manifold is stable and the saddle manifold is unstable. The stability of the NREMS manifold is dependent on its position relative to the fold curve $\mathcal{F}_R^-$: its component on $\mathcal{S}_R^-$ is stable, but the stability of the component on the $\mathcal{S}_R^r$ is more complicated. 

An analysis of the eigenvalues of the equilibria of \eqref{three-ts-fast-h-0} in the neighbourhood of $\mathcal{F}_R^-$ (i.e., points of $\mathcal{M}_{WN}$ close to $\mathcal{F}_R^-$) is given in the Supplementary Material S3. 
There are two main results.  Firstly, if the equilibrium is very close to $\mathcal{F}_R^-$, it will have one real and two complex eigenvalues (these eigenvalues all have negative real part if the equilibrium lies on $\mathcal{S}_R^-$).  Secondly, when the equilibrium lies slightly above $\mathcal{F}_R^-$ (i.e. with $R > R_f^-$), a Hopf bifurcation occurs.   

\begin{remark}\quad\vspace*{-2ex}
\begin{enumerate}
\item The point $\beta_R=\beta_R^*$ where $\mathcal{F}_R^-$
and the $WN$-critical manifold meet is key 
for understanding the occurrence of NREMS-REMS cycling, as discussed further in \secref{sec:dynamics}. 
\item Equations \eqref{three-ts-fast-h-0} are equivalent
to the fast-timescale equations studied in \cite{behn2012fast}.
\end{enumerate}
\end{remark}

\section{Perturbed dynamics and NREMS-REMS cycling}\seclab{sec:dynamics}

We now consider the qualitative dynamics of the 
equivalent systems \{\eqref{three-ts-slow}, \eqref{three-ts-inter}, \eqref{three-ts-fast}\} for $\tau_W, \varepsilon_R>0$ sufficiently small for various parameter regimes.
In particular, we explain the mechanism by which changes in the parameter $\beta_R$ shift the system from switching between wake and NREMS to switching between wake and NREMS-REMS cycling.  When NREMS-REMS cycling occurs, we explain how each REMS bout is initiated and terminated and when the switch from NREMS-REMS cycling to wake occurs.

Core to understanding the overarching dynamics is how the multiple timescales lead to dynamics that traverse the different folded critical manifolds. Generically, from an arbitrary initial  condition, trajectories first follow closely the dynamics given by the first (fast) layer problem, see equations \eqref{three-ts-layer},  in which the fast variables $R$ and $S$ evolve but the other variables ($W, N, h, c$) are constant.  When trajectories approach an equilibrium of this first layer problem, corresponding to an  attracting piece of the $R$-critical manifold,  $W, N, h$, and $c$ evolve following closely the first reduced problem described by system \eqref{three-ts-reduced}. In the neighbourhood of the attracting piece of the $R$-critical manifold away from the fold curves, the time evolution of $W, N, h$ and $c$ is further governed by the intermediate timescale as given by the second layer problem \eqref{three-ts-layer-2} in which $h$ and $c$ are constant and $W, N$ evolve.  %
Trajectories approach an equilibrium of the second layer problem corresponding to an attracting piece of the $WN$-critical manifold.  

\begin{remark}\quad\vspace*{-2ex}\label{remark:fixedRapprox}
\begin{enumerate}
    \item In the neighbourhood of the attracting $R$-critical manifold, the dynamics of trajectories towards the attracting $WN$-critical manifold occur on the intermediate timescale.  The flow of these trajectories away from the folds $\mc{F}_R^\pm$ can be helpfully approximated by solutions to \eqref{three-ts-layer-2} with $R=0$ (for flow near $\mathcal{S}_R^-$ ) or $R=1$ (for flow near $\mathcal{S}_R^+$). 
    \item For fixed $R=\bar{R}$, equilibria of \eqref{three-ts-layer-2} form an approximation, $\mathcal{M}_{WN\bar{R}}$, of the $WN$-critical manifold for $R$ near $\bar{R}$.  For $\bar{R}=0$, the manifold $\mathcal{M}_{WN0}$ shares the same `Z'-shape as exemplified earlier for the $WN$-critical manifold at $\beta_R=3$ (\figref{fig:c_on_WNmanifold}).
    \item In the intermediate timescale dynamics \eqref{three-ts-layer-2} with $R=\overline R$, heteroclinic orbits exist between the folds, $\mathcal{F}_{WN\bar{R}}^\pm$, of $\mathcal{M}_{WN\bar{R}}$ and the NREMS and wake manifolds, $\mathcal{S}_{WN\bar{R}}^{w,n}$, of $\mathcal{M}_{WN\bar{R}}$.  These heteroclinic orbits persist as ghost channels \cite{Koch_2024} on the $(W,N,R=\bar{R})$ plane as $h$ increases through $\mathcal{F}_{WN\bar{R}}^+$ during wake and decreases through $\mathcal{F}_{WN\bar{R}}^-$ during sleep.  Fixed-$R$ approximations are discussed further in Supplementary Material Section S4. 
\end{enumerate} 
\end{remark}

Finally, once in the neighbourhood of the $WN$-critical manifold (away from the folds $\mc{F}_{WN}^\pm$), flow is primarily determined by the slow timescale evolution of $h$ and $c$, as given by the second reduced problem, \eqref{slow-flow}. 
\begin{remark}
The second reduced problem \eqref{slow-flow} can be explicitly solved to give 
\begin{align}
h(t) =  \left \{ \begin{array}{lcl}
h_0 \, e^{(t_0-t)/\tau_{hs}}   & \mbox{for} & W<\theta_W, \\[4pt]
1 - (1-h_0) \, e^{(t_0-t)/\tau_{hw}}   & \mbox{for} & W>\theta_W,
\end{array} \right . \eqlab{hsol}
\end{align}
where $h_0 = h(t_0)$.  Hence $h(t)$ is monotonically increasing during wake and monotonically decreasing during sleep. 
\end{remark}
 In the following section we will investigate when this generic picture holds and when the dynamics near folds will start playing a role. We will start with the case $A=0$, implying that the circadian drive is constant at $c=0$ and only the slice through the $WN$-critical manifold at $c=0$ is relevant for the dynamics. This slice is always `Z'-shaped. When $A=0$, we will refer to this slice as the $WN$-critical manifold.
 

\subsection{Switching between wake and NREMS ($A=0$)}
Switching exclusively between wake and NREMS occurs when $\beta_R < \beta_R^\ast$, i.e., when the $WN$-critical manifold lies fully on the lower $R$-critical manifold $\mathcal{S}_R^-$.  A typical timeseries is shown in \figref{fig:wake-NREM-cycling}(a). The timeseries highlights the monotonic increase of $h$ during wake, the monotonic decrease of  $h$ during sleep and the switch from $W$ high, $N$ low during wake and $W$ low, $N$ high during NREMS.  The underlying geometric structure explains these dynamics.

Supposing, without loss of generality, that a trajectory has reached the neighbourhood of the wake branch (where $W = W_\infty(\overline R_\infty, N, \overline{S}_\infty) \simeq 1, N = N_\infty(W, \overline{S}_\infty, h) \simeq 0$).  Then on the slow timescale $h$ monotonically increases, and the trajectory evolves towards the fold $\mc{F}_{WN}^+$.  At $\mathcal{F}_{WN}^+$, the $\mc{S}_{WN}^w$ branch ceases to exist and the trajectory evolves on the intermediate timescale to reach the NREMS branch $\mc{S}_{WN}^n$ (where $W = W_\infty(\overline R_\infty, N, \overline{S}_\infty) \simeq 0, 
N = N_\infty(W, \overline{S}_\infty, h) \simeq 1$).  
Once in the neighbourhood of the NREMS branch, evolution is again on the slow timescale. Since $h$ now monotonically decreases the trajectory evolves towards the fold $\mc{F}_{WN}^-$. On reaching the fold,  the NREMS branch ceases to exist and the dynamics evolve on the intermediate timescale to return to the wake branch. The switch between wake and NREMS as a function of $h$ is shown on the $WN$-critical manifold, see \figref{fig:wake-NREM-cycling}(b, right hand panel).   

The shape of the closed loop shown near the lower sheet of the $R$-critical manifold  \figref{fig:wake-NREM-cycling}(b, left panel) is largely dictated by the intermediate timescale dynamics.  These dynamics can be approximated well by solutions to \eqref{three-ts-layer-2} with $R=0$ (Remark \ref{remark:fixedRapprox}), which are shown in grey in \figref{fig:wake-NREM-cycling}(c).  In particular, we note that the flow of solutions to \{\eqref{three-ts-slow}, \eqref{three-ts-inter}, \eqref{three-ts-fast}\} during transitions between NREMS and wake closely follow ghost channels on the $(W,N,R=0)$ plane (see dashed dark grey lines in \figref{fig:wake-NREM-cycling}(c), for $h=0.66964,0.0626$).

The switching between wake and NREMS as trajectories evolve near the `Z'-shaped $WN$-critical manifold has been similarly described in the two-timescale analysis of the DBB model \cite{behn2012fast}, see \figref{fig:overview}.  At this point, the main difference between the two- and three-timescale analysis is that the three-timescale analysis shows how the $WN$-critical manifold is positioned within the $R$-critical manifold and identifies the intermediate timescale heteroclinic ghosts which organise the flow during switching between wake and NREMS. 

\begin{figure}[ht!] 
		\centering
\includegraphics{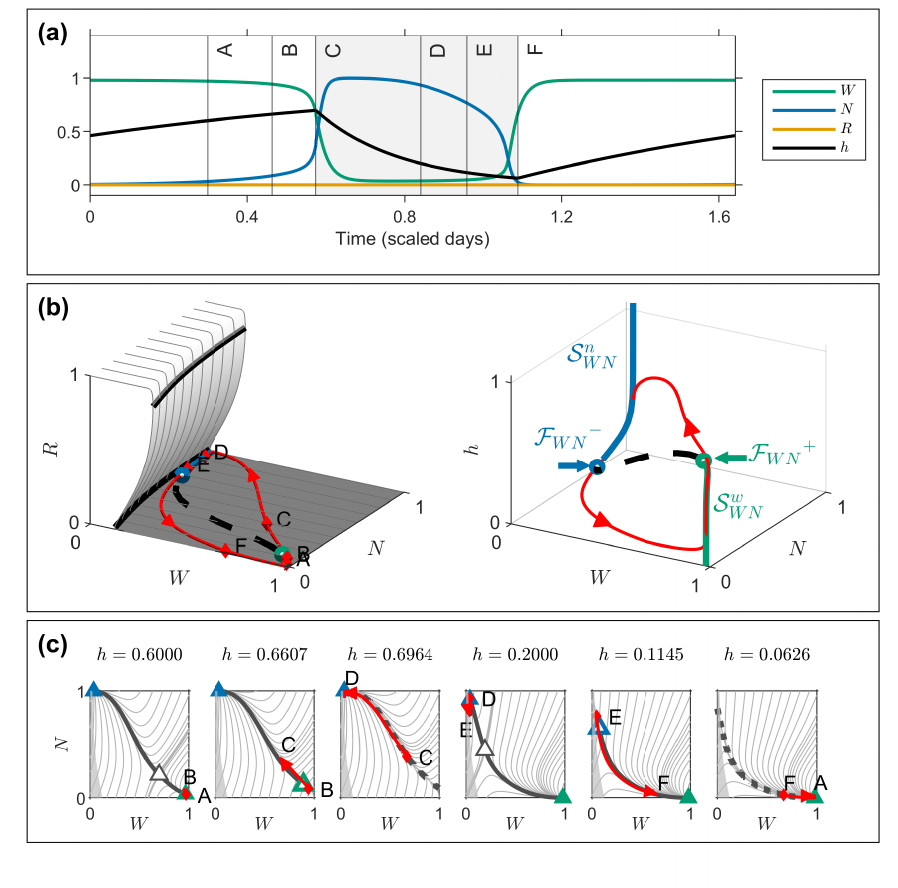}
	\caption{{\bf Wake-NREMS cycling ($\beta_R=3$)}.
    (a) Timeseries for $W,N,R,h$ across one wake-NREMS cycle.  
    (b) The trajectory (red) projected on the $W,N,R$-subspace (lefthand panel) and projected on the $W,N,h$-subspace (righthand panel).  Also shown are the $R$-critical manifold (grey) and the $WN$-critical manifold (blue for the NREMS branch  $\mathcal{S}_{WN}^n$, black dashed for $\mathcal{S}_{WN}^x$, green for the wake branch $\mathcal{S}_{WN}^w$).   In the $W,N,R$-subspace it can be seen how the trajectory hugs the lower surface of the $R$-critical manifold  $\mathcal{S}_R^-$ and switches between $\mathcal{S}_{WN}^w$ and $\mathcal{S}_{WN}^n$.  The $W,N,h$-subspace shows how the trajectory evolves along the wake branch as $h$ increases towards $\mathcal{F}_{WN}^+$, at which point the trajectory switches to the NREMS branch. Then $h$ decreases until it reaches the fold point  $\mathcal{F}_{WN}^-$  and the trajectory returns to the wake branch.  
    (c) As the trajectory switches from one stable $WN$-critical manifold branch to the other, the path that the trajectory takes can be approximated well by solutions to \eqref{three-ts-layer-2} with $R=0$ (grey lines).  Triangular markers indicate the fixed, $R=0$ approximation of the $WN$-critical manifold, $\mathcal{M}_{WN0}$.  Heteroclinic orbits, and their ghost channels, are shown as solid and dotted dark grey lines, respectively.  The light grey shaded strips indicate regions of the $(W,N,R=0)$ plane with $W<W_f^-$.
}
\figlab{fig:wake-NREM-cycling}
\end{figure}

\clearpage

\subsection{NREMS-REMS cycling ($A=0$)}
Increasing $\beta_R$ translates the position of the $R$-critical manifold, as illustrated in \figref{Rmanifold}(b). For $\beta_R > \beta_R^\ast\approx4.4501$, at least part of the NREMS branch of the $WN$-critical manifold lies on the unstable part of the $R$-critical manifold and in the approximate $WN$-dynamics with $R=0$, part of the $WN$-critical manifold $\mc{M}_{WN0}$ lies beyond the projection of the fold $\mc{F}_R^-$.  Broadly, it is at the point $\beta_R\approx \beta_R^*$ that NREMS-REMS cycling becomes possible. However, to understand the details of NREMS-REMS cycling it is first helpful to expand on the fast-intermediate timescale analysis near the fold $\mc{F}_R^-$ (see also \secref{sec:WN-interaction-Rfold}).  From this, we gain insight into the switching of trajectories between $\mathcal{S}_R^-$ and $\mathcal{S}_R^+$, which is a requirement for REMS. 

\subsubsection{Fast-intermediate timescale dynamics: dynamics near $\mathcal{F}_R^-$ ($h$ fixed)}\seclab{sec:dynamics_near_Rfold}
Since critical slowing down of the fast-timescale near $\mathcal{F}_R^-$ means the separation between fast- and intermediate timescales breaks down, system \eqref{three-ts-fast-h-0} is better suited to explain the dynamics of trajectories evolving near $\mathcal{F}_R^-$ where `jumps' into REMS can occur.

As described in \secref{sec:WN-interaction-Rfold}, a Hopf bifurcation occurs for $\mathcal{S}_{WN}^n \in \mathcal{S}_R^r$.   For a given $h$, the periodic orbits created during the Hopf bifurcation have small oscillations in $R$; we call these periodic orbits `\emph{small $R$ orbits}' (SROs).  Using MATCONT \cite{MatCont} we find that for $\beta_R<5.77$, the Hopf bifurcation is subcritical leading to unstable oscillations, whereas for $\beta_R>5.77$, the Hopf bifurcation is supercritical.  In both cases, the SROs are small canard cycles, evolving close to both $\mathcal{S}_R^-$ and the repelling $\mathcal{S}_R^r$ (\figref{fig:LREs}(a,b)(ii)).  The `fate' of the SROs as a function of the parameter $h$ depends on $\beta_R$, as shown for two values of fixed $\beta_R$:  $\beta_R^*<\beta_R=4.5<5.77$ and $\beta_R=8>5.77$ 
in \figref{fig:LREs}(a,b)  respectively.  

For $\beta_R=4.5$, the unstable SROs undergo a canard explosion \cite{Krupa_2001}, growing in amplitude over a short interval of decreasing $h$, before reaching a fold bifurcation of limit cycles at which stable limit cycles are born. These limit cycles wrap around the $R$-critical manifold, crossing $\mathcal{S}_R^+$.  We call these orbits  `\emph{large $R$ orbits}' (LROs).  In \figref{fig:LREs}(a)(i), the $WN$-critical manifold is shown along with LROs (yellow). The SROs are too small to be seen when plotted in the $(h,N)$ plane. In panel (ii), the unstable SROs and their explosion to LROs are shown in the $W,N,R$-subspace.  

For $\beta_R=8$, the stable SROs grow until they collide with the unstable branch $\mathcal{S}_{WN}^x$ of the $WN$-critical manifold, at which point they are destroyed in a homoclinic bifurcation, see \figref{fig:LREs}(b).  The LROs exist for $h$-values significantly larger than the $h$-values for which SROs exist.  Thus, unlike the $\beta_R=4.5$ case, we do not observe a canard explosion leading to the formation of LROs as $h$ is varied for $\beta_R=8$.  Instead, LROs form from a homoclinic bifurcation with the saddle branch $\mathcal{S}_{WN}^x$.  

  \begin{figure}
    \centering
    \includegraphics[width=0.8\linewidth]{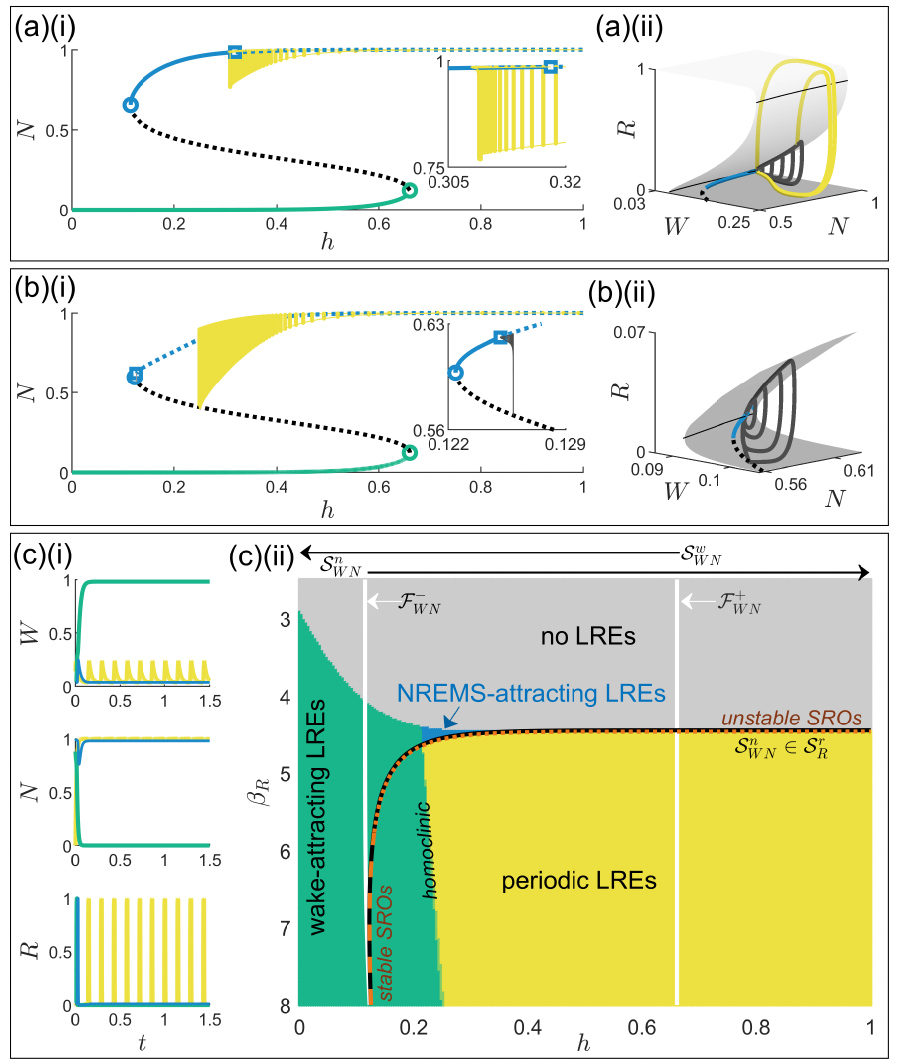}
    \caption{{\bf Large $R$ excursions (LREs) for values of $h$ and $\beta_R$}.  
    (a,b)(i) The $WN$-critical manifold in the $h,N$-subspace for $\beta_R=4.5$ (a) and $\beta_R=8$ (b).  Hopf bifurcations are indicated with square markers. (a)(ii) Small $R$ orbits (SROs, dark grey) `explode' into LROs (yellow) as $h$ is varied. 
    (b)(ii) SROs (dark grey) terminate in a homoclinic bifurcation with the unstable saddle-node point. 
    (c)(i) Examples of wake-attracting (green), NREMS-attracting (blue) and periodic (yellow) LREs plotted with respect to time.  
    (c)(ii) Diagram indicating regions of existence for each type of LRE as well as the folds $\mathcal{F}_{WN}^\pm$ (white), the curve representing the intersection of  the $WN$-critical manifold and $\mathcal{F}_R^-$ (black), and curves of Hopf bifurcations (orange; subcritical: dotted, supercritical: dashed).  Note that on this scale the black and orange curves appear almost co-incident.}
    
    \figlab{fig:LREs}
\end{figure}

\subsubsection{Transitions from $\mathcal{S}_R^-$ to $\mathcal{S}_R^+$ ($h$ fixed)}\seclab{sec:SRminus_to_SRplus}
We describe four mechanisms by which a trajectory, evolving near $\mathcal{S}_R^-$, may `jump' towards $\mathcal{S}_R^+$.  Firstly, the trajectory may be attracted to an LRO.  Secondly, the eigenvalue analysis 
(Supplementary Section S3)
shows that equilibria of the $WN$-critical manifold in the close neighbourhood of $\mathcal{F}_R^-$ have a pair of complex conjugate eigenvalues.  From our observations, the two dimensional eigenspace corresponding to the complex eigenvalues approximately lies in the $(W,R)$ plane, and thus causes spiralling around $\mathcal{F}_R^-$.   Therefore, if a solution to \eqref{three-ts-fast-h-0} is in the neighbourhood of $\mathcal{S}_{WN}^n$ near $\mathcal{F}_R^-$, it can be swept up towards $\mathcal{S}_R^+$, even if no LRO is present.  Thirdly, the eigenvalue analysis  (\secref{sec:3d-analysis}) shows that as equilibria of the $WN$-critical manifold on $\mathcal{S}_R^-$ move further from $\mathcal{F}_R^-$, they transition from having one real negative eigenvalue and two complex conjugate eigenvalues (with negative real part) to having three real negative eigenvalues.  The local stable manifold of the $WN$-critical manifold equilibrium can be such that solutions of \eqref{three-ts-fast-h-0} are drawn towards $\mathcal{F}_R^-$ whilst `en route' to the equilibrium, and jumps to $\mathcal{S}_R^+$ can occur.  Fourthly,  if there is no formal attractor near $\mathcal{F}_R^-$, a solution to \eqref{three-ts-fast-h-0} with $R\approx 0$ can still be drawn towards $\mathcal{F}_R^-$, following the flow described by a ghost channel attached to the "NREMS" attractor $\mathcal{S}_{WN0}^n$ in the approximate $(W,N,R=0)$ dynamics (see Remark \ref{remark:fixedRapprox} and Supplementary Section S4). 

\subsubsection{Flow on $S_R^+$ and transition to $S_R^-$ ($h$ fixed)}{\seclab{sec:SRplus_to_SRminus}}
As stated earlier, for the default parameters and $A=0$, $\beta_R<33.7922$, the $WN$-critical manifold does not sit on $\mathcal{S}_R^+$ and there are therefore no equilibria of the second layer problem on $\mathcal{S}_R^+$.  The omega limit sets of solutions to \eqref{three-ts-fast-h-0}  near $\mathcal{S}_R^+$ can be understood by considering the relative size of $W_\infty(N,R,S)$ in the region $0<W\le W_f^+$.  
There,  $\tn{min}(W_\infty(N,R,S))\approx 0.6293 > W_f^+$ (taking $N=1, R=R_f^+$ and $S=S_\infty(0)$).    Thus, solutions starting near $\mathcal{S}_R^+$ move towards larger $W$.  Once the solutions enter the neighbourhood of the fold curve $\mathcal{F}_R^+$, they become attracted to $\mathcal{S}_R^-$ on the fast timescale.  
Hence, for the parameters in Supplementary Table S1, 
and for $A=0$, $\beta_R <33.7922$, all trajectories evolving near $\mathcal{S}_R^+$ eventually evolve towards $\mathcal{S}_R^-$.

Solutions to \eqref{three-ts-layer-2} with fixed $R=1$ (see Remark \ref{remark:fixedRapprox}) also provide helpful insight into the flow near $\mathcal{S}_R^+$. Restricted to low-moderate values of $h$ (as occurs during sleep), the approximated $WN$-critical manifold, $\mathcal{M}_{WN1}$ is just a single wake branch.  This branch, $\mathcal{S}_{WN1}^w$ has $W\approx1,N\approx0$.  Thus, solutions to \eqref{three-ts-fast-h-0} near $\mathcal{S}_R^+$ evolve towards large $W$, and follow a path that can be described by the ghost channel formed from the $\mathcal{F}_{WN1}^-$-$\mathcal{S}_{WN1}^n$ heteroclinic orbit (see Supplementary Fig.~S2(c). 

\subsubsection{Fast-intermediate timescale dynamics: Large $R$ excursions (LREs) ($h$ fixed)}\seclab{sec:LREs}
Having described how a trajectory can jump from $\mathcal{S}_R^-$ to $\mathcal{S}_R^+$ (\secref{sec:dynamics_near_Rfold}), and from $\mathcal{S}_R^+$ to $\mathcal{S}_R^-$ (\secref{sec:SRplus_to_SRminus}), we are now in a position to characterise the types of solutions that contain REMS bouts.  Importantly, we emphasise that both periodic limit cycles and hysteretic behaviour can contribute to orbits that switch between $\mathcal{S}_R^-$ and $\mathcal{S}_R^+$.  We call these periodic and hysteretic structures `\emph{large $R$ excursions}' (LREs).  More precisely, LREs are solutions of   
\eqref{three-ts-fast-h-0} that, for fixed $(h,\beta_R)$, $h\in[0,1]$ and initial conditions on  $\mathcal{S}_R^-$, transition to $\mathcal{S}_R^+$ before transitioning back to $\mathcal{S}_R^-$.


For different combinations of the parameters $(h,\beta_R)$, and the remaining parameters set at their default values given in Supplementary Table S1 
with $A=0$, we investigated the existence of LREs in \eqref{three-ts-fast-h-0} by taking initial conditions on the edge of $\mathcal{S}_R^-$, i.e., on $\mathcal{F}_R^-$, and on the edges of $\mathcal{S}_R^-$  where $N=0$, $W=1$ and $N=1$.  We simulated for 20 days and found three main categories of LREs: 
\begin{enumerate}
    \item A nearly-periodic LRE, where the solution, attracted to an LRO, jumps again to $\mathcal{S}_R^+$ (\figref{fig:LREs}(c)(i), yellow solution), or
    \item A NREMS-attracting LRE, where the solution after jumping to $\mathcal{S}_R^+$ is subsequently attracted to the NREMS branch $\mathcal{S}_{WN}^n$ (\figref{fig:LREs}(c)(i), blue solution), or
    \item A wake-attracting LRE, where the solution after jumping to $\mathcal{S}_R^+$ is subsequently attracted to the wake branch $\mathcal{S}_{WN}^w$ (\figref{fig:LREs}(c)(i), green solution).
\end{enumerate}

In panel (c)(ii) of \figref{fig:LREs} we have plotted regions of existence of each LRE in the $(h,\beta_R)$ plane. Points are labelled as a particular type of LRE if at least one of the set of initial conditions led to that type of LRE.  If none of the initial conditions led to an LRE, the point was marked as `no LRE'.  For most $(h,\beta_R)$ values, LRE solutions co-existed with no LRE solutions.  For a few exceptional $(h,\beta_R)$ values lying on the boundary between wake-attracting LREs and NREMS-attracting/periodic LREs, two types of LRE co-existed.  The curve along which the $WN$-critical manifold intersects $\mathcal{F}_R^-$ (see \secref{sec:WN-interaction-Rfold}) is shown as a black curve in \figref{fig:LREs}(c)(ii).  Curves generated using MATCONT \cite{MatCont} for $\mathcal{F}_{WN}^\pm$ (white) and the line of Hopf bifurcations (orange) are also shown.

Whether a trajectory forms a wake-attracting LRE or a NREMS-attracting/periodic LRE depends on the `landing' position of the trajectory when it falls off $\mathcal{S}_R^+$.  For a curve of special $(h,\beta_R)$ values, there exists a homoclinic orbit that runs from $\mathcal{S}_{WN}^x$, past $\mathcal{F}_R^-$ and over $\mathcal{S}_R^+$ before returning to $\mathcal{S}_{WN}^x$ (one could view this as a `saddle'-attracting LRE).  This homoclinic orbit separates the wake-attracting LREs from the NREMS-attracting/periodic LREs.  In \figref{fig:LREs}(c)(ii), it forms the border between the green and blue/yellow regions.  Having returned to $\mathcal{S}_R^-$, whether a trajectory follows a NREMS-attracting LRE or a periodic LRE is highly sensitive to the values of $h$ and $\beta_R$, and to initial conditions.  For example, when $\beta_R=4.5$ and $h=0.31$, the NREMS branch $\mathcal{S}_{WN}^n$ is stable, coexisting with stable periodic LREs (\figref{fig:LREs}(a)(i), inset). Initial conditions determine to which attractor the trajectory converges.  Note that for this $(h,\beta_R)$ value, unstable SROs also exist. 

\subsubsection{NREMS-REMS cycling (with $h$ dynamics)}\seclab{sec:NREMS-REMS-cycling-soln}
Now, finally, returning to the full system \{\eqref{three-ts-slow}, \eqref{three-ts-inter}, \eqref{three-ts-fast}\} we can understand how REMS is initiated, how NREMS-REMS cycling occurs and how it is terminated.  We consider $(h,\beta_R)$ in the region of existence of LREs.

As for wake-NREMS switching, suppose without loss of generality that a trajectory has reached the neighbourhood of the wake branch (where $W = W_\infty(\overline{R}_\infty, N, \overline{S}_\infty) \simeq 1, N = N_\infty(W, \overline{S}_\infty, h) \simeq 0$).  Then on the slow timescale $h$ monotonically increases, and the trajectory evolves towards the fold $\mc{F}_{WN}^+$.  At $\mathcal{F}_{WN}^+$, the $\mc{S}_{WN}^{w,x}$ branches cease to exist, and the $WN$-critical manifold consists only of the NREMS branch $\mathcal{S}_{WN}^n$.  The flow of the trajectory at this point, which occurs on the intermediate timescale, depends on what attractors remain near $\mathcal{S}_R^-$.  Possible attractors are the $\mathcal{S}_{WN}^n$ branch (if stable) and/or LROs; both attractors draw trajectories towards $\mathcal{F}_R^-$.  As a trajectory is drawn towards $\mathcal{F}_R^-$, it passes through $W=\theta_W$, triggering the switch from wake to NREMS and $h$ starts to monotonically decrease. 

Upon reaching the neighbourhood of $\mathcal{F}_R^-$, the trajectory can `jump off' $\mathcal{S}_R^-$ and follow the fast flow to reach the neighbourhood of $\mathcal{S}_R^+$.  The precise details around how the trajectory `jumps off' depends on the parameters: for $h>h_b^-$ (i.e. to the right of the $\mathcal{F}_{WN}^-$ line in \figref{fig:LREs}(c)(ii)), jumping may occur via one of the first three mechanisms described in \secref{sec:SRminus_to_SRplus}.  As the trajectory evolves from  the neighbourhood  $\mathcal{S}_R^-$ to the neighbourhood  $\mathcal{S}_R^+$, $R$ increases through $\theta_R$ so the transition from NREMS to REMS occurs. Once in the neighbourhood of $S_R^+$, dynamics follow the intermediate timescale (\secref{sec:SRplus_to_SRminus}) until the fold $\mathcal{F}_R^+$ is reached and trajectories return on the fast timescale to the lower sheet of the $R$-critical manifold $S_R^-$, transitioning back to NREMS as $R$ decreases through $\theta_R$. 

On landing in the neighbourhood of  $S_R^-$, whether there is a return to wake or another REMS bout depends on the value of $h$ and $\beta_R$.  As $h$ decreases through sleep, we track slowly across \figref{fig:LREs}(c)(ii), moving from right to left.  If, after a REMS bout, $(h,\beta_R)$ are in the region of existence of periodic LREs, further REMS bouts may occur.  If $(h,\beta_R)$ are in the region of existence of wake- or NREMS-attracting LREs, then at most one further REMS bout can occur.

A return to wake and the termination of NREMS-REMS cycling can occur in two ways.  First, if after a REMS bout a trajectory converges to $\mathcal{S}_{WN}^n$ (i.e. the trajectory has completed a NREMS-attracting LRE), then NREMS is terminated by the same mechanism as the termination of sleep in \figref{fig:wake-NREM-cycling}, i.e. upon the destruction of  $\mathcal{S}_{WN}^n$ at  $\mathcal{F}_{WN}^-$ on further decrease of $h$.  Second, termination of NREMS-REMS cycling occurs when a trajectory, after completing REMS, `lands' in the neighbourhood of $\mathcal{S}_R^-$ in the basin of attraction of the wake branch, $\mathcal{S}_{WN}^w$ of the $WN$-critical manifold.  The homoclinic orbit (i.e. the saddle-attracting LRE) plays a key `separatrix' role in this transition out of NREMS-REMS cycling and into wake.  

For illustration, we show one example solution of the equivalent systems \{\eqref{three-ts-slow}, \eqref{three-ts-inter}, \eqref{three-ts-fast}\} with $\beta_R=8>\beta_R^*$ (\figref{fig:REM_NREM__cycling}; see also Supplementary Section S5).
During the first NREMS bout, the trajectory is drawn towards a tube of periodic LREs that wrap about the $R$-critical manifold.  The trajectory completes three periodic LREs as $h$ slowly evolves.  During the fourth NREMS bout, $h$ decreases through the value at which the homoclinic bifurcation shown in \figref{fig:LREs}(c)(ii) occurs (the corresponding homoclinic orbit is depicted in \figref{fig:REM_NREM__cycling}(b)(i) as a black loop).  Thus, the final REMS bout is a wake-attracting LRE, and the transition to wake occurs as the trajectory `lands' on $\mathcal{S}_R^-$ in the basin of attraction of the wake branch $\mathcal{S}_{WN}^w$.

During most of the NREMS and REMS bouts, the flow of the trajectory near $\mc{S}_R^\pm$ is approximated well by considering the intermediate timescale flow with $R=1$ (for REMS, \figref{fig:REM_NREM__cycling}(c)) and $R=0$ (for NREMS/wake, \figref{fig:REM_NREM__cycling}(d)).  We emphasise that during REMS, the trajectory follows a ghost channel that terminates at $\mathcal{S}_{WN1}^w$.  As the night progresses, the ghost channel `weakens', corresponding to $h$ decreasing further beyond $\mathcal{F}_{WN1}^-$ (see Supplementary Section S4). 
We will revisit the weakening of ghost channels when we discuss REMS duration in \secref{sec:REMduration}.

\begin{figure}
		\centering
                \includegraphics{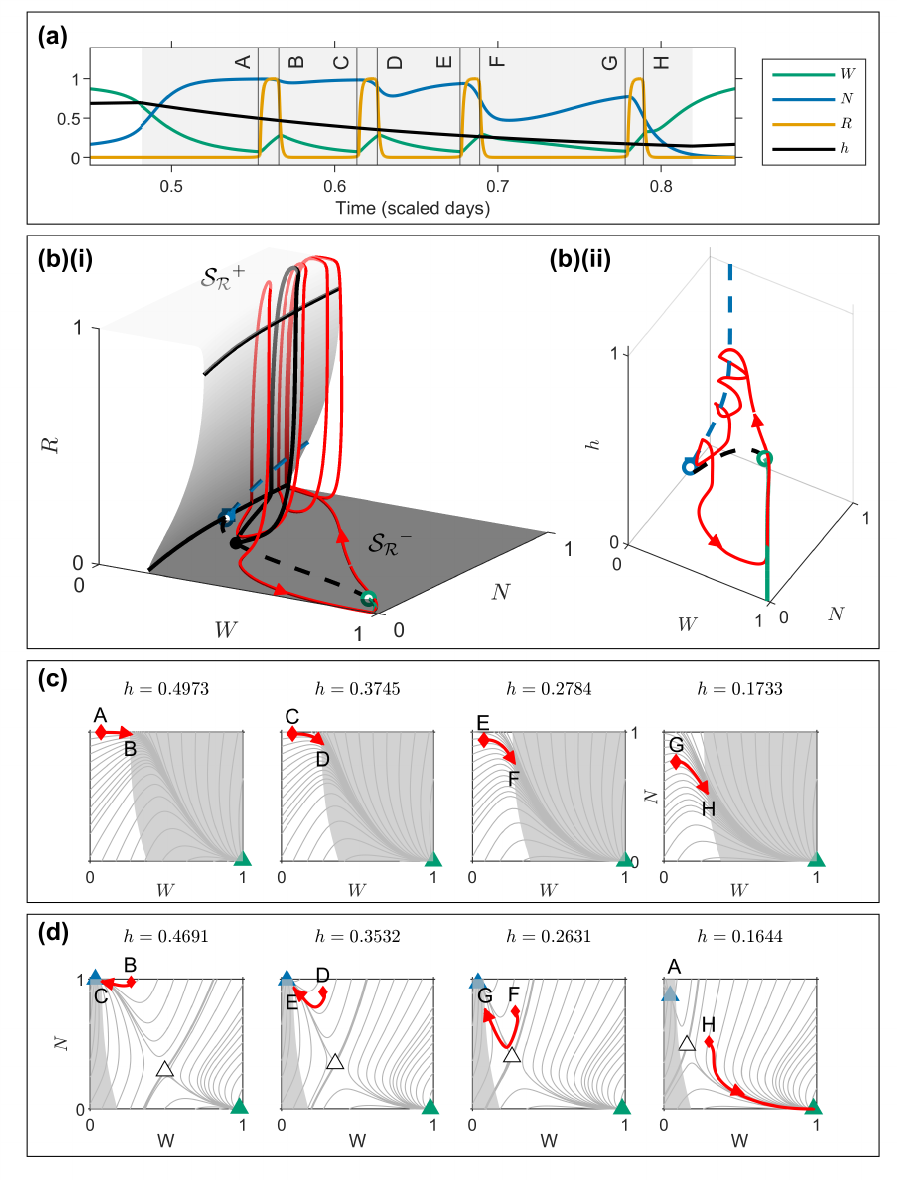}
	\caption{{\bf Wake and NREMS-REMS cycling}.  (a) Timeseries for $W,N,R,h$ across a sleep period (shaded in grey). 
    (b) The trajectory in $W,N,R$-subspace (i) and $W,N,h$-subspace (i) together with the $R$-critical manifold ((i) only) and the $WN$-critical manifold. The black solid loop is a homoclinic orbit.  (c,d) The flow of the trajectory is approximated by the phase planes for fixed $R=1$ and $R=0$ respectively.  The grey shaded regions in (c) and (d) represent regions of the $(W,N,R=1)$ and $(W,N,R=0)$ planes with $W>W_f^+$ and $W<W_f^-$, respectively. For further discussion of the fixed-$R$ 
    approximations see Supplementary Section S4. 
   } 
\figlab{fig:REM_NREM__cycling}
\end{figure}

\subsection{NREMS-REMS cycling ($A \neq 0$)}\seclab{sec:dynamics_circadian}
So far we have considered the case with $A$ set to zero, effectively eliminating the second slow variable $c$ representing the circadian oscillation.  We now consider $A$ non-zero with the default value of $A=1.4286$ as in 
Supplementary Table S1.
The effect of the circadian drive is to translate the
$R$-critical manifold, see \figref{Rmanifold} along the plane $g_{SR}C_s(S_\infty(c)) + \beta_R = 0$, and alter the $WN$-critical manifold as shown in \figref{fig:c_on_WNmanifold}. Together these changes mean that the value of $\beta_R^\ast$ is dependent on $c$ and the regions of existence for the different kinds of LREs shift. Hence, a time-varying circadian drive effectively adds a third axis to the `bifurcation' set in \figref{fig:LREs}(c)(ii) along which all the regions shown in \figref{fig:LREs}(c)(ii) are shifted.

The dynamics as $h$ and $c$ co-vary can then be understood as a slow evolution through that three-dimensional bifurcation set.  In addition to the four mechanisms identified in \secref{sec:SRminus_to_SRplus}, switching from NREMS to REMS can then occur because of the $c$-dependent changes in the position of the critical manifolds. This mechanism for entry into REMS is similar to `rate tipping', a type of tipping point behaviour in which trajectories fail to remain attracted to a manifold whose position in phase space is time-dependent \cite{Ashwin2012}.   In addition, for some parameter values and initial conditions,
$h$ and $c$ can co-vary in such a way that trajectories track along $\mathcal{F}_R^-$ for some time, leading to extended periods of NREMS. 

The added complexity as a consequence of adding circadian rhythmicity is further highlighted through the map of sleep onset times.

\section{Sleep onset map of the Diniz Behn \& Booth model}\seclab{sec:circle}

Inspired by the circle map of sleep onset times in the two-process model, Diniz Behn \& Booth constructed a map of sleep onset times for their model in \cite{booth2017map}. This map describes
how the circadian phase $\phi$ at one sleep onset maps to the circadian phase at the next sleep onset. However, as indicated in \cite{booth2017map} and we will also see below, there are some challenges in defining such a map for this higher dimensional system. On the other hand, the map is very useful in drawing out the additional features of adding circadian variation. Several of these additional features can be explained with the geometric structures associated with the three-timescale description.

Following a similar procedure to that outlined in \cite{booth2017map}, we derived sleep onset maps for a range of different $\beta_R$ values as follows. First, for fixed $\beta_R$, we chose some $\phi \in [0,2\pi)$ and 
solved equations \eqref{WNfold}-\eqref{WNfold_nonhyp} with $c=A\cos(\omega \phi)$ for the high-$W$, low-$N$ saddle-node point on the fold curve $\mathcal{F}_{WN}^+$ which marks the beginning of the transition from wake to sleep. 
From our observations, $\mathcal{F}_{WN}^+$ occurs on $\mathcal{S}_R^-\subset \mathcal{S}_R^a$, well away from the fold curve $\mc{F}_R^-$. This has two implications: on $\mathcal{S}_R^a$, $\tn{tr}\lp\tn{DF}(W, N, R, S,h) \rp < 0 $ and  one can take the limit $R\to 0$.  Thus, non-hyperbolicity condition \eqref{WNfold_nonhyp} reduces to
\begin{align} \eqlab{WNfold_nonhyp2}
    \frac{\gamma_N \gamma_W}{g_{NW} g_{WN}} &= 4 W_b^{\pm}(1-W_b^{\pm})N_b^{\pm}(1-N_b^{\pm}) \sech^2\left(\frac{N_b^{\pm}}{\gamma_N}\right) \sech^2 \left(\frac{W_b^{\pm}}{\gamma_W} \right).
    \end{align}
Second, using the saddle-node point on $\mathcal{F}_{WN}^+$ as an initial condition, we solved system \eqref{system-5d} for 20 days. During the simulation, MATLAB's built-in event solvers were used to identify the times of sleep onset ($W$ decreasing through $W=\theta_W$) and REMS onset ($R$ increasing through $R=\theta_R$). 
For the $n^{th}$ sleep onset time, we calculated the circadian phase of sleep onset, $\Phi_n$, as the difference between the sleep onset time and the time of the immediately preceding circadian minimum.  We also recorded the number of REMS bouts within each sleep episode by counting the number of REMS onsets.  This procedure was then repeated for different 
phases $\phi$ covering the interval $[0,2\pi)$. 

The procedure is based on the observation that, during wake, trajectories contract rapidly to the wake 
manifold $\mathcal{S}_{WN}^w$. As $h$ increases, the wake 
manifold is then followed until the fold curve $\mathcal{F}_{WN}^+$ is reached and the trajectory leaves the wake 
manifold and enters sleep ($W<\theta_W$). 
However, strictly speaking the trajectory is in the neighbourhood rather than exactly on the $WN$-critical manifold and sleep onset does not occur exactly at the fold curve $\mathcal{F}_{WN}^+$ but nearby.
For many solutions, this distinction makes little difference to the resulting dynamics and sleep onset times. However, there are some exceptions 
which complicate the definition of the map. We will discuss these now.

There are some circadian phases $\Phi_n$ for which the above algorithm cannot detect a corresponding sleep onset.  This was noted in \cite{booth2017map}, where the authors describe such sleep onset phases as being part of a `wake-promoting zone'. 
In the wake-promoting zone, instead of falling asleep from $\mathcal{F}_{WN}^+$, a trajectory instead remains near the wake 
component $\mathcal{S}_{WN}^w$ of the $WN$-critical manifold.  
When the trajectory does eventually leave the wake 
manifold and enter sleep, the sleep onset occurs at a later circadian phase. In \cite{booth2017map} adjusted initial conditions are used to force the onset of sleep
for phases in the wake-promoting zone.
 Here, we repeat the algorithm above (for $\phi \in [0,2\pi)$), but instead of using $\mathcal{F}_{WN}^+$ as the initial condition, we adjust the initial condition so that $W=W_b^+-0.1$ which brings the initial condition past the saddle 
 manifold $\mathcal{S}_{WN}^x$.  The sleep onset phases, generated from both the normal and adjusted initial conditions, are used to form a map of sleep onset times: the circadian phase of the $(n+1)^{th}$ sleep onset is plotted against the circadian phase of the $n^{th}$ sleep onset.  The resulting sleep onset maps constructed for a selection of  $\beta_R$ values are shown in \figref{fig:maps_manifolds}(a).  

\begin{figure}
    \centering
    \includegraphics[width=1\linewidth]{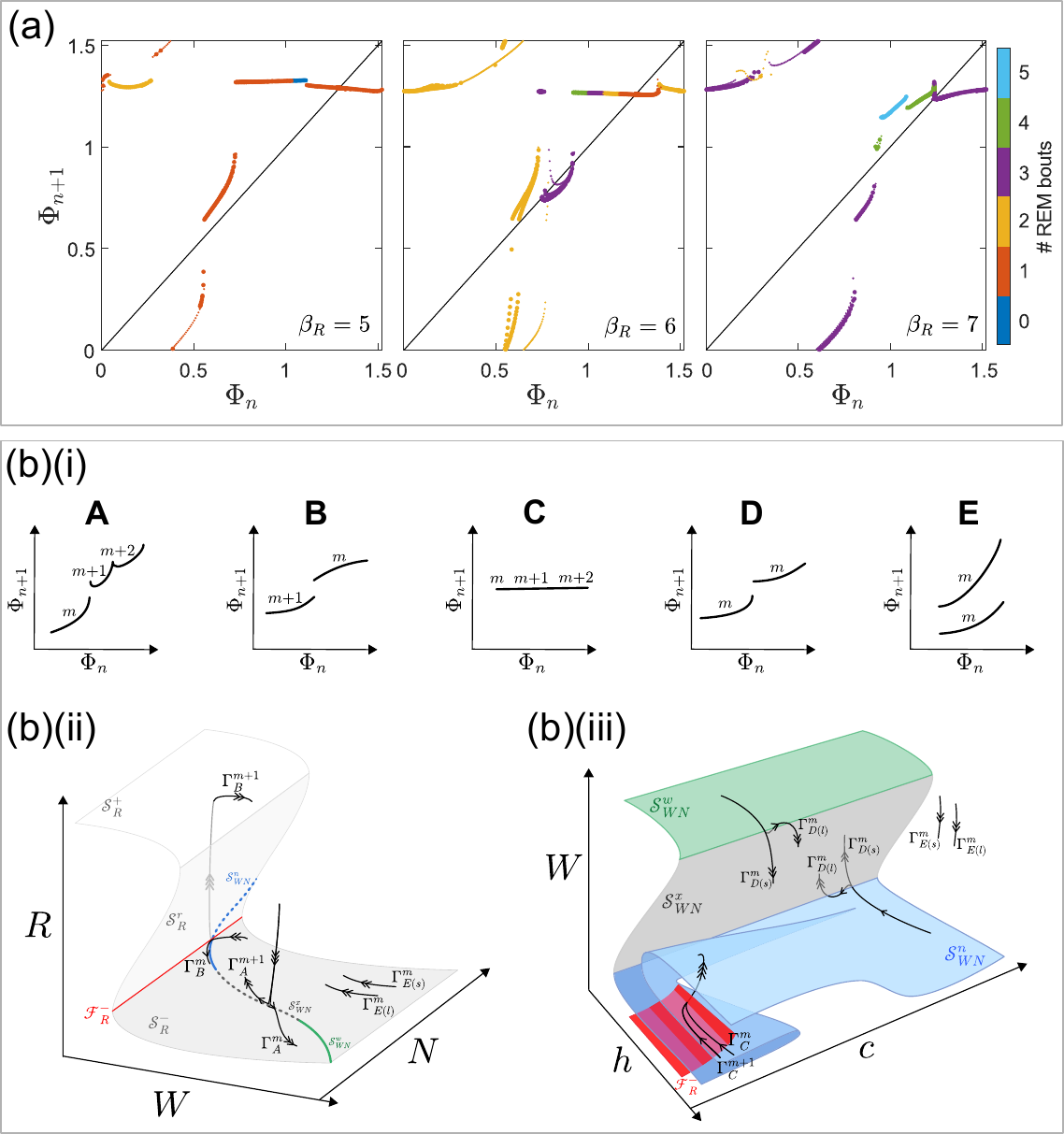}
    \caption{\textbf{Sleep onset map representation of the Diniz Behn \& Booth (DBB) model.} (a) Maps for $\beta_R=5,6,7$, with branches coloured according to the number of REMS bouts in the corresponding model solutions.  Smaller markers in the maps indicate points in the `wake-promoting zone' that are generated using adjusted initial conditions. (b) Schematic illustration of the relationship between (i) five map features (labelled A-E) and the dynamics of trajectories $\Gamma_{A\text{-}E}^m$ around the (ii) $R$- and (iii) $WN$-critical manifolds, where $m$ indicates the number of REM bouts.  }
    \figlab{fig:maps_manifolds}
\end{figure}

Our geometric understanding of the DBB model provides insight into the various features of the map and explains the sensitivity to initial conditions. Indeed, `tipping point' structures in the model geometry allow trajectories --- with sleep onsets at near identical circadian phases --- to diverge in phase space, causing a change in overall sleep-wake cycle length (which manifests as a gap in the map) and/or a change in REMS bout number. Below we describe several examples and direct the reader to \cite[Section 8.3]{Bernasconi2026} for further details.

First, two trajectories evolving closely together in phase space may exit a period of REMS and `land' on either side of the homoclinic orbit that wraps around the $R$-critical manifold (see trajectories labelled $\Gamma_{A}^m$ in \figref{fig:maps_manifolds}(b)).  As the homoclinic orbit acts as a separatrix, one trajectory may enter into an additional REMS bout, while the other enters the wake state.  This mechanism seems to underlie gaps in the map where the longer sleep-wake cycle has an additional REMS bout (e.g. $\beta_R=7, \Phi_n \approx 0.95$).  In these cases, the derivative is large on both sides of the gap (positive on one side, negative on the other). 
The large derivative is indicative of the rapid change in length of the sleep-wake cycle, caused by slowing as the trajectories `land' near $\mathcal{S}_{WN}^x$ on $\mathcal{S}_R^-$.  
For some circadian phases, trajectories may `land' near the homoclinic orbit and track along the saddle manifold $\mathcal{S}_{WN}^x$, following a canard-like flow, before they either enter into another REMS bout or enter into the wake state.  In these cases, a cusp occurs in the map, see for example \figref{fig:maps_manifolds}(a) with $\beta_R=7$ and $\Phi_n\approx 1.24$.

Second, two trajectories (see those labelled $\Gamma_B^m$ in \figref{fig:maps_manifolds}(b)) may both approach $\mathcal{F}_R^-$, but slight differences in initial conditions result in one trajectory entering REMS, while the other tracks - on the slow timescale - along $\mathcal{S}_{WN}^n$.  Since trajectories follow the fast timescale to enter REMS, and follow the intermediate timescale on $\mathcal{S}_R^+$, entry into REMS can be a mechanism by which trajectories `escape' slow dynamics on $\mathcal{S}_R^-$.  In the maps, this can manifest as gaps bordered by branches where the branch with the shorter sleep-wake cycle has more REMS bouts than the branch on the other side of the gap.  Both branches appear to have finite derivatives on either side of these gaps, see for example \figref{fig:maps_manifolds}(a) with $\beta_R=5$ and $\Phi_n\approx 0.3$ or $\Phi_n\approx 1.1$.

The divergence of trajectories as they approach $\mathcal{F}_R^-$ also partly underlies continuous branches in the map with changing REMS bout numbers (e.g. $\beta_R=6, \Phi_n \in (0.9,1.3)$).  A requirement for this feature of the map seems to be the existence (as $c\to-A$) of a disconnected branch in the fixed-$c$ slices of the $WN$-critical manifold (see trajectories labelled $\Gamma_{C}^m$ in \figref{fig:maps_manifolds}(b)).  Trajectories that diverged (with one entering REMS, and the other remaining in NREMS) may converge along this disconnected branch, unable to reach $\mathcal{F}_R^-$ until changes in circadian drive have brought $\mathcal{F}_R^-$ across the disconnected branch, or the disconnected branch is destroyed.  In this way, the disconnected branch of the $WN$-manifold acts as a gate, preventing entry into a final REMS bout, and (regardless of past REMS history) the overall sleep-wake cycle length is the same for each trajectory.

We also observe gaps in the map across which the REMS bout number does not change (see trajectories labelled $\Gamma_{D}^m$ in \figref{fig:maps_manifolds}(b) and the map at $\beta=7$ and $\Phi_n\approx 0.8$ in \figref{fig:maps_manifolds}(a)).  As discussed in work by the Diniz Behn \& Booth and collaborators these gaps can be related to tangencies \cite{booth2017map,SkeldonDerksBooth2017, Bernasconi2026}.

We have observed non-uniqueness in the maps (see trajectories labelled $\Gamma_{E}^m$ in \figref{fig:maps_manifolds}(b) as well as $\beta=6$ and $\Phi_n\approx0.55$ in \figref{fig:maps_manifolds}(a)). This is not surprising: the DBB model defines sleep onset/offset as the time when $W=\theta_W$.  This can occur for varied combinations of the variables  $c, h, N, R, S$. Even small differences in these variables mean that trajectories are exposed to slightly different dynamics in phase space, meaning that trajectories can diverge, causing a difference in sleep-wake cycle length and non-uniqueness in the map.  While non-uniqueness was noted in \cite{booth2017map}, it appeared restricted to points of the map generated using adjusted initial conditions.  In contrast, we find that non-uniqueness is a more systemic deficit of the map: non-uniqueness occurs even when only non-adjusted initial conditions (i.e. $W=W_b^+$) are used.  

\section{Modelling features of human REMS}{\seclab{sec:REMduration}}

Core features of sleep in humans are that sleep onset is typically to NREMS, wake typically occurs from REMS and the time spent in REMS in each NREMS-REMS cycle increases across the night.  In some neurological sleep disorders, sleep onset can be to REMS (SOREMS). 

For the default parameters of the DBB model, wake occurs from NREMS and the duration of REMS changes little across the night.  So far we have focussed on varying $\beta_R$. Varying other parameters in the model usually preserves essential features, such as the existence of the $R$-critical manifold and $WN$-critical manifold, but shifts their relative position. In  \figref{fig:parameter_effects_sleep_timing} we highlight how sleep structure changes as a function of eight of the model parameters, focussing on those related to activation of the REMS-promoting neuronal population. This figure highlights the richness of behaviour in the DBB model: there are parameter values where sleep is composed entirely of NREMS, or entirely of REMS (e.g. for low inhibition of the REMS-promoting neuronal population by the wake-promoting neuronal population $g_{WR}$).  For many parameter values sleep onset occurs to NREMS, but, for example, for high values of $g_{SR}$ there is an almost immediate transition to REMS, as happens at SOREMS.

Notable in all the panels shown in \figref{fig:parameter_effects_sleep_timing} is that the duration of REMS bouts tends either to remain fairly constant, or to shorten during sleep.  This is in contrast to experimental observations indicating that in humans the duration of REMS bouts typically increases across the night \cite{Dement1957Cyclic,Feinberg1974,Cajochen2024}.  
\begin{figure}[h!]
\centering
\includegraphics[trim={0 1.8cm 0 0},clip]{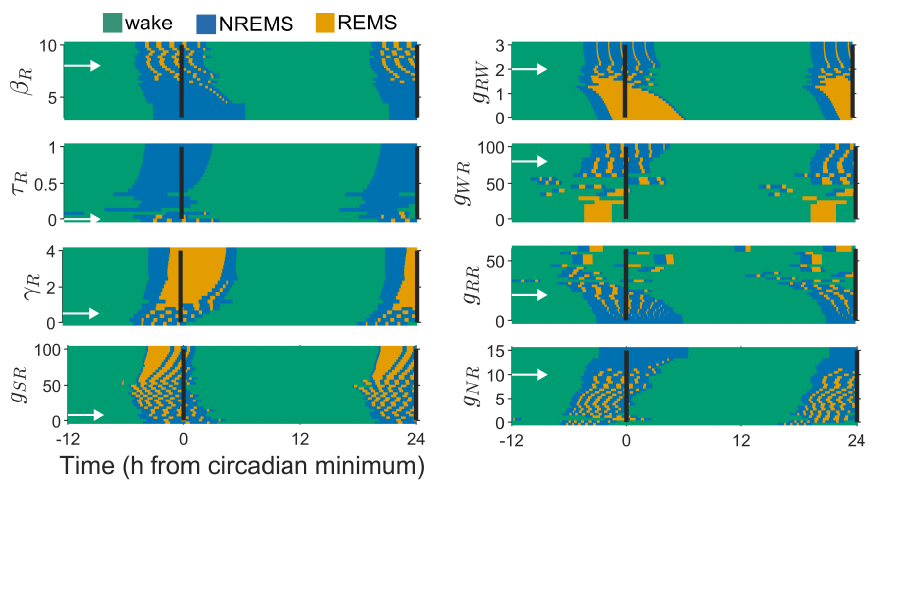}
\caption{{\bf NREMS-REMS cycling in the Diniz Behn \& Booth (DBB) model as a function of parameters}. Parameters were varied from their default values (white arrows).  The DBB model was integrated for a 90-day period to remove transients; shown here are the final 36 hours of the integration.  Black vertical lines indicate the circadian minimum. 
}
\figlab{fig:parameter_effects_sleep_timing}
\end{figure}

Based on the structure of the manifolds, one can see that the duration of REMS bouts is essentially the time it takes for trajectories to move  from their `landing' point in the neighbourhood of $\mathcal{S}_R^+$ to  the fold $\mathcal{F}_R^+$\footnote{Similarly, the  duration of the second and subsequent NREMS bouts is essentially the time it takes for trajectories to move from their `landing' point in the neighbourhood of $\mathcal{S}_R^-$ to  the fold $\mathcal{F}_R^-$.}. Two reasonable metrics for the duration of REMS are (i) the distance between the fold curves $\mc{F}^+_R$ and  $\mc{F}^-_R$ 
(see Supplementary Fig.~S3(b)), 
and (ii) the velocity of trajectories evolving near $\mathcal{S}_R^+$.  Intuitively, progressively increasing the distance between $\mathcal{F}_R^\pm$, and/or progressively `slowing down' trajectories near $\mathcal{S}_R^+$, would result in a progressive lengthening of REMS.

Neither of these mechanisms occur in the DBB model.  First, in the DBB model, the position of  the fold curves $\mc{F}^+_R$ and  $\mc{F}^-_R$ are independent of $h$. While $c$ does shift the position of the fold curves, its effect on both 
is similar and thus the distance between $\mathcal{F}_R^-$ and $\mathcal{F}_R^+$ is approximately constant across the night.  Second, the velocity of trajectories evolving near $\mathcal{S}_R^+$ tends to increase across the night.  This can be understood from the $R=1$ approximation of the intermediate timescale dynamics, see Remark \ref{remark:fixedRapprox}.  Namely, trajectories follow a ghost channel towards $\mathcal{S}_{WN1}^w$, 
\figref{fig:REM_NREM__cycling}(c).  
The ghost channel informs not only the position of the trajectory in phase space, but also provides insight into the velocity of the trajectory.  In line with critical slowing down phenomena, the closer a trajectory (in the $(W,N,R=1,S,h,c)$-subspace) is to $\mathcal{F}_{WN1}^-$ (and  $\mathcal{M}_{WN1}$ more generally), the slower its velocity.  As sleep progresses, $h$ decreases, increasing the distance to the $\mathcal{M}_{WN1}$ manifold 
(see Supplementary Fig. S3(c)). 
and effectively weakening both the attraction to, and the slow-down effect of, the ghost channel.  As a result, there is a tendency for trajectories in the neighbourhood of $\mathcal{S}_R^+$ to speed up as the night progresses.  They may also take a more diagonal course across $\mathcal{S}_R^+$ (see \figref{fig:REM_NREM__cycling}(c)).  
The net effect of this is that REMS duration either remains fairly constant throughout the night (if the change in course across $\mathcal{S}_R^+$ offsets the speeding up of the trajectories) or decreases.

\begin{figure}
    \centering
    \includegraphics[width=0.8\linewidth]{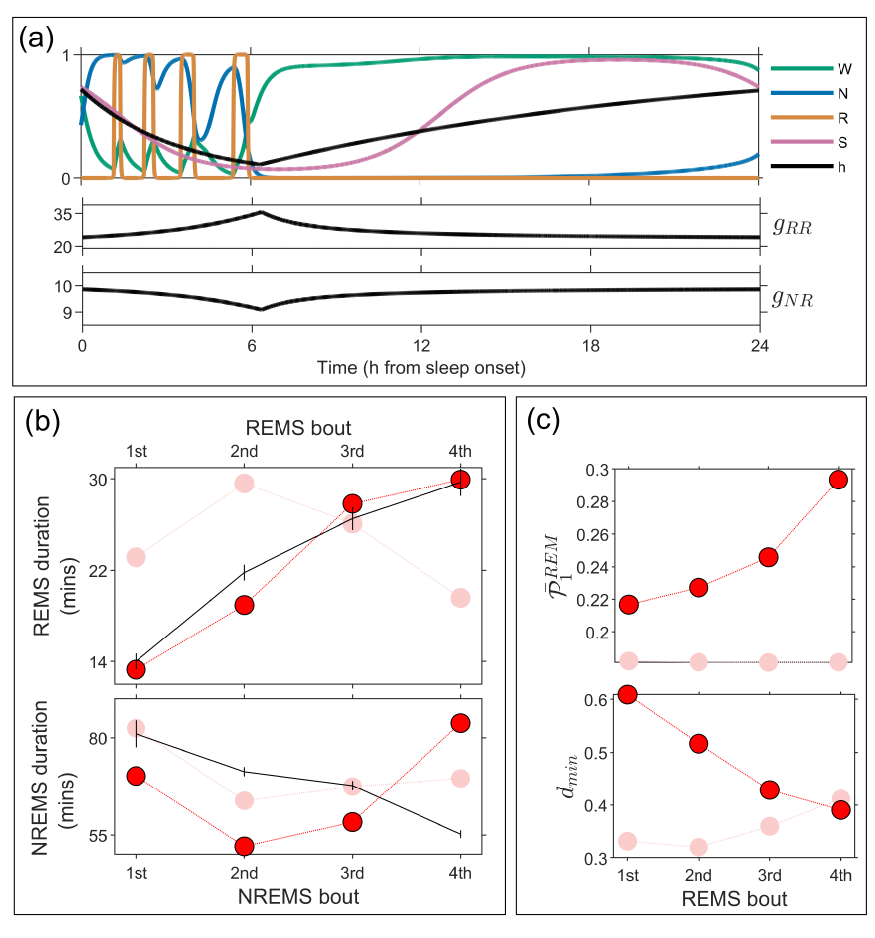}
    \caption{{\bf Modelling increasing duration of REMS across
    sleep}.  (a) Solution to the modified DBB model, in which $g_{RR}$ and $g_{NR}$ respectively increase and decrease during sleep.  (b) REMS and NREMS durations from the modified solution (red), plotted alongside the durations from the original solution (faded red) and mean $\pm$ SE data in humans reported by \cite{Feinberg1974} (black).  (c) In contrast to the original solution, the progressive lengthening of REMS in the modified solution is reflected by an increase in the width of $\mathcal{S}_R^+$, $\bar{\mathcal{P}}_1^{REM}:= W_f^+(N_{on}) -W_f^-(N_{on})$, and a decrease in the distance between the solution at REMS onset and the $R=1$-approximated $WN$-critical manifold,
    $d_{min} := \min_{X\in \mathcal{M}_{WN1}}\left(\sqrt{\sum_X(X_{on}- X)^2}\right)$, where $X=(W,N,h,c)$ and $X_{on}$ is the value of $X$ at REMS onset (with $W_{on}=W_f^-(N_{on})$). See Supplementary Section S6
    for 
    more details.}
    \figlab{fig:REM-modification}
\end{figure}
To further investigate if adapting the DBB model can result in REMS bout lengthening across the night and motivated by the two metrics that contribute to REMS duration, we replace the parameter $g_{RR}$ by $g_{RR}+1.5/h$, and $g_{NR}$ by $g_{NR}-0.1/h$.  Thus over the course of a sleep period
$g_{RR}$ increases and $g_{NR}$ decreases resulting in a shift of $\mathcal{F}_R^\pm$ towards larger $W$.  Moreover, changes in $g_{RR}$ have a more pronounced effect on $\mathcal{F}_R^+$ than on $\mathcal{F}_R^-$, because $\tanh\left(R_f^+/\gamma_R\right)\gg \tanh\left(R_f^-/\gamma_R\right)$, cf. eq. \ref{eq:fold_eq2}.  Consequently, as sleep progresses, $\mathcal{S}_R^+$ widens and the distance that trajectories have to cover close to $\mathcal{S}_R^+$ increases.  Changes in $g_{RR}$ and $g_{NR}$ do not directly affect $\mathcal{M}_{WN1}$.  However, as a consequence of the widening of $\mathcal{S}_R^+$, REMS onsets occur at values of $h,c$ that place the trajectory progressively closer to $\mathcal{M}_{WN1}$, and the slow-down effect of the ghost channel becomes stronger.  

\begin{remark}
Making $g_{RR}$ and $g_{NR}$ dependent on $h$ effectively enhances REMS disinhibition, in line with suggested physiological mechanisms for REMS lengthening \cite{DijkCzeisler1995}.    
\end{remark}
\figref{fig:REM-modification} (see also Supplementary Section S7 
shows a numerical solution of the modified DBB model, together with estimates of the durations of the REMS bouts across the night, and the REMS metrics for the modified solutions. We note that while successful in capturing increasing durations of REMS, NREMS durations were also increased.


\section{Discussion}\seclab{sec:conc}
No mathematical model has yet captured quantitatively and in detail many of the observed features of REMS in humans.  
Moreover, developing models that contain sufficient mechanistic detail while still retaining explainability is a challenge.  In this paper, we have sought to better understand one popular wake-NREMS-REMS model, the DBB model, and assess the extent to which this model can capture typical features of human sleep.  We set out to answer three primary questions about the DBB model. What is the mechanism by which NREMS-REMS cycles occur? What determines the structure of NREMS-REMS cycling in a single night? What determines the structure of sleep onset maps constructed from the DBB model? 

Broadly, we found that switching between the states of wake and NREMS occurs at tipping points of the intermediate timescale manifold (the $WN$-critical manifold), while switching between NREMS and REMS occurs at tipping points of the fast timescale manifold (the $R$-critical manifold). It is the slow evolution of the homeostatic and circadian processes which drive the tipping between different states.  In general, when the $WN$-critical manifold lies entirely on the lower sheet of the $R$-critical manifold, $\mathcal{S}_R^-$, stable cycles which switch between the states of wake and NREMS occur.  On increasing $\beta_R$, the transition from stable solutions that switch between wake and NREMS and solutions that exhibit NREMS-REMS cycling occurs when the $WN$-critical manifold and lower fold of the $R$-critical manifold interact.  This interaction allows solutions to access the upper attracting sheet of the $R$-critical manifold, $\mathcal{S}_R^+$; the flow on $\mathcal{S}_R^+$ determines properties of REMS.  For instance, the duration of REMS is related to the velocity of trajectories as they move across the `width' of $\mathcal{S}_R^+$, and the number of REMS bouts is determined by the `landing' position point of trajectories as they transition from $\mathcal{S}_R^+$ to $\mathcal{S}_R^-$.  In short, the extra geometric structure provided by the $R$-critical manifold yields greater insight into model behaviour in a NREMS-REMS cycling regime than the two-timescale analysis by Diniz Behn \& Booth (see \figref{fig:overview}). For a further comparison of our analysis and the analysis presented by Diniz Behn \& Booth, we direct readers to \cite[Section 7.4]{Bernasconi2026}.  

The three-timescale five-dimensional nature of the DBB model reveals additional complexity. Critical slowing down close to the lower fold $\mathcal{F}_R^-$ of the $R$-critical manifold means that the multiple timescale separation can break down. The complexity is exacerbated by the fact that the manifolds shift in position as a function of one of the slow variables ($c$). Some of the more complicated phenomena we observe are analogous to those seen in other multiple timescale systems; for example, we found that canards and canard explosions affect the transition from NREMS to REMS and delayed loss of stability can affect the duration of NREMS bouts.
In neuronal models with multiple timescales small-amplitude oscillations (SAOs) can also occur in the vicinity of the intersection between the supercritical manifold and the fold set, leading to mixed-mode oscillations (MMOs) that consist of SAOs and large-amplitude excursions (LAOs) \cite{krupa2008mixed, kaklamanos2022bifurcations, kaklamanos2023geometric}. While we have observed such trajectories in a variation of the DBB model without the variable $S$ and the circadian drive $c$, we have not (yet) observed such behaviour in the version studied here.  We found that `ghosts' or `ghost dynamics' are another important feature for understanding the flow on the intermediate timescale. Perhaps best known  in the context of critical slowing down that occurs in the neighbourhood of saddle-node bifurcations, (see e.g. \cite{Strogatz_2024}), here, we find ghost dynamics in the more generalised sense recently introduced in \cite{Koch_2024}. 
We note that we have primarily focussed on varying $\beta_R$, but there is undoubtedly further complexity to be revealed, as is
already evident from \figref{fig:parameter_effects_sleep_timing}.

In terms of the map of sleep onset times, we found the higher dimensionality of the DBB model and the inclusion of a REMS state make both the construction of the maps and their interpretation more challenging than for the two-process model.  The resulting map is not a circle map in the traditional sense in that it is not unique, but, as we have seen, it is valuable in understanding features of the dynamics.   In particular, the map provides insight into the effect of circadian phase on solutions.

Here we used a sinusoid to model the circadian rhythm whereas in the standard DBB model with circadian rhythmicity \cite{booth2017map}, the circadian rhythm is modelled by the output of a van der Pol oscillator. Parameter values for the van der Pol oscillator are such that it operates in the weakly nonlinear regime giving a close to sinusoidal output.  Intrinsic  circadian rhythms in humans are not 24 hours \cite{Duffy_2011}. Circadian  rhythms are entrained to operate on a 24-hour day through the interaction with timing cues, of which the dominant cue is the light-dark cycle \cite{Duffy_2005}. The light-dark interaction with the circadian pacemaker has been extensively modelled as a forced van der Pol oscillator \cite{Kronauer_1999, Hilaire_2007}  and incorporated in models of sleep timing  (e.g. \cite{Phillips_2012,Skeldon_2017,Skeldon_2023}). Replacing the output of the van der Pol oscillator with a sinusoid does not change the underlying geometric structures or the mechanistic understanding of NREMS-REMS  cycles.   However, in doing so we remove the ability to capture the relationship between the timing of sleep and wake and the 24-hour day. This could readily be re-introduced.

The underlying geometric structure gives a solid framework to understand how REMS
is regulated in the DBB model. By varying parameters, see \figref{fig:parameter_effects_sleep_timing}, we have seen some of the richness of the possible different patterns of NREMS-REMS cycling across the night. These include multiple different numbers of REMS bouts and SOREMS.  The model is consistent with the idea that forced awakening resets the NREMS-REMS cycle \cite{Grozinger_2002}, as, in general, solutions must pass from wake through NREMS before entering REMS.  The model could also be extended, through the addition of noise, to permit considerable day-to-day variability in the amount and distribution of REMS.  Non-uniqueness in the sleep onset maps and the presence of various tipping point structures (e.g. folds, homoclinics) mean that slight changes in parameters or initial conditions can change the number (and duration) of REMS bouts.

Understanding the structure of the DBB model also highlights the challenge of modelling the increase in duration of REMS bouts across the night. In our adaptation, we were able to capture the increasing REMS bout duration but only at the expense of also increasing NREMS duration. Further exploration of the parameters is warranted. Natural further extensions would be to include REMS homeostasis \cite{Aeschbach2011}.

Overall, there is considerable further scope for closer comparison with experimental observations. Given the complexity of even this relatively minimalistic model, with its multiple timescales and considerable number of parameters (approximately 40), understanding the geometric structure is key to understanding the robustness of any conclusions and guide future model adaptions for improved
model-data agreement.

\section*{Acknowledgements}
The authors thank Prof.\ Derk-Jan Dijk, Director of the Surrey Sleep Research Centre, for helpful discussions and Reuben Ebling for the animation in Supplementary Section S2.

\section*{Funding}
RB was supported by a Breaking Barriers PhD studentship from the University of Surrey. ACS is supported by the UK Dementia Research Institute [award number UKDRI-7206] through UK DRI Ltd, principally funded by the UK Medical Research Council, and additional funding partner Alzheimer’s Society.  ACS is also supported by the National Institute for Health Research (NIHR) Oxford Health Biomedical Research Centre (BRC), (NIHR203316).

\bibliographystyle{siam}
\bibliography{refs}

\appendix

\newpage
{\bf \Large Supplementary Material}

\setcounter{page}{1} 
\setcounter{equation}{0}
\setcounter{figure}{0}
\setcounter{section}{0}
\renewcommand{\theequation}{S\arabic{equation}}
\renewcommand{\thefigure}{S\arabic{figure}}
\renewcommand{\thetable}{S\arabic{table}}
\renewcommand{\thesection}{S\arabic{section}}

\section{Default parameter values}
\mbox{}
\begin{table}[htbp]
    \centering
    \caption{Parameter values and relation to the Diniz Behn \& Booth  (DBB)
    notation.} 
    \begin{tabular}{ccccc}
    \hline 
    \hline 
     Parameter & DBB parameter label & Value in \cite{booth2017map} &
     Scaled value & Scaling \\
    \hline
    \hline 
    \multicolumn{2}{l}{Firing rate parameters} & &\\
    \hline 
       $\tau_W$ & $\tau_W$    & $23$ min     & 0.0243 & {$\tau_W / \chi \tau_{hw}$}\\
       $\tau_N$  & $\tau_N$    & $ 10$ min    & 0.0106 & {$\tau_N / \chi \tau_{hw}$}\\
       $\tau_R$   & $\tau_R$    & $1$ min      & 0.0011 & {$\tau_R / \chi \tau_{hw}$}\\
       $\tau_{S}$  & $\tau_{SCN}$ & $0.5$ min   & 0.00053 & {$\tau_S / \chi \tau_{hw}$}\\
    \hline 
    \multicolumn{2}{l}{Sensitivity of response parameters} & & \\
    \hline 
       $\alpha_W$   & $\alpha_W$  & $0.4$     & 1 &  {$\alpha_W/\alpha_W$}\\ 
       $\alpha_N$   & $\alpha_N$  & $0.2$     & 1 & {$\alpha_N/\alpha_N$}\\ 
       $\alpha_R$   & $\alpha_R$  & $0.1$     & 1 & {$\alpha_R/\alpha_R$}\\ 
       $\alpha_S$   & $\alpha_{SCN}$ & $0.7$  & 1 & {$\alpha_S / \alpha_S$}\\ 
    \hline 
    \multicolumn{2}{l}{Half-activation threshold parameters} & & \\
    \hline 
       $\beta_W$  & $\beta_W$    &  $0.4$          & 1  & {$\beta_W / \alpha_W$}\\ 
       $\beta_{R}$ & $\beta_{R}$  & $0.8$ (varied) &  8 (varied) & {$\beta_R / \alpha_R$}\\ 
       $\beta_{S}$ & $\beta_{SCN}$  & $0.1$        &   0.1429 & {$\beta_S / \alpha_S$}\\ 
    \hline 
    \multicolumn{2}{l}{Sensitivity of release parameters} & & \\
    \hline 
   $\gamma_{W}$ & $\gamma_{NE}$   & $5$   & 0.8333 & {$\gamma_W / W_{max}$}\\
   $\gamma_{N}$ & $\gamma_{G}$    & $2.5$   & 0.5 & {$\gamma_N / N_{max}$} \\
   $\gamma_{R}$ & $\gamma_{ACh}$  & $2.5$ & 0.5 & {$\gamma_R / R_{max}$}\\
   $\gamma_{S}$ &  $\gamma_{S}$   & $4$   & 0.5714 & {$\gamma_S / S_{max}$}\\
    \hline 
    \multicolumn{2}{l}{Maximum firing rate parameters} & & \\
    \hline 
   $W_{max}$ &  $W_{max}$ & $6$ Hz & 1 & {$W_{max} / W_{max}$}\\  
   $N_{max}$ &  $N_{max}$ & $5$ Hz & 1 & {$N_{max} / N_{max}$}\\  
   $R_{max}$ &  $R_{max}$ & $5$ Hz & 1 & {$R_{max} / R_{max}$}\\ 
   $S_{max}$ &  $S_{max}$ & $7$ Hz & 1 & {$S_{max} / S_{max}$}\\  
    \hline 
    \multicolumn{2}{l}{Coupling constants} & &\\
    \hline 
    $g_{NW}$  & $g_{G, W}$   & $1.5$   & 3.75  & {$g_{NW} /\alpha_W$}\\
    $g_{RW}$  & $g_{ACh, W}$ & $0.8$   & 2  & {$g_{RW} / \alpha_W$} \\
    $g_{WN}$  & $g_{NE, N}$  & $1.5$   & 7.5  & {$g_{WN} / \alpha_N$}\\
    $g_{WR}$  & $g_{NE, R}$  & $8$     & 80  & {$g_{WR} / \alpha_R$}\\
    $g_{NR}$  & $g_{G, R}$   & $1$     & 10  & {$g_{NR} / \alpha_R$}\\
    $g_{RR}$  & $g_{ACh, R}$ & $2.2$   & 22  & {$g_{RR} / \alpha_R$} \\
    $g_{SW}$  & $g_{S, W}$   & $0.5$ & 1.25  & {$g_{SW} / \alpha_W$}\\
    $g_{SN}$  & $g_{S, N}$   & $0.1$ & 0.5  & {$g_{SN} / \alpha_N$}\\
    $g_{SR}$  & $g_{S, R}$   & $0.8$ & 8  & {$g_{SR} / \alpha_R$}\\
    \hline 
    \multicolumn{2}{l}{Homeostatic parameters} & & \\
    \hline 
      $h_{max}$   & $H_{max}$     & $323.88$     & 1 & {$h_{max} / h_{max}$}\\
      $\tau_{hw}$ &  $\tau_{hw}$  & $946.8$ min  & 1 & {$\tau_{hw} / \tau_{hw}$}\\ 
      $\tau_{hs}$ &  $\tau_{hs}$  & $202.2$ min  & 0.2136 & {$\tau_{hs} / \tau_{hw}$}\\ 
       $k_1$      &  $k_1$        & $0.1$        & 0.5 &  {$k_1 / \alpha_N$}\\  
       $k_2$      &  $k_2$        & $0.0045$     & 7.2873 &  {$k_2 h_{max} / \alpha_N$}\\  
       \hline 
    \multicolumn{2}{l}{Wake threshold parameter} & & \\
       \hline 
    $\theta_W$ & $\theta_W$ & $4$ Hz & 0.6667    & {$\theta_W / W_{max}$}\\  
    \hline
    \end{tabular}
    \label{tab:params_newnotation}
\end{table}
\clearpage

\begin{table}[htbp]
    \centering
    \caption{Parameter values and relation to the Diniz Behn \& Booth  (DBB)
    notation for parameters not in \cite{booth2017map}.} 
    \begin{tabular}{ccccc}
    \hline 
    \hline 
     Parameter & DBB parameter label & Value in DBB & 
     Scaled value & Scaling \\
    \hline
    \hline 
    \multicolumn{2}{l}{Circadian parameters} & & \\
    \hline 
    $A$ & - & $1$, from \cite{athanasouli2022bifurcations} & 1.4286 & $1 /\alpha_S$ \\
    $\omega$ & - & $\pi/720$, from \cite{athanasouli2022bifurcations} & 4.1312 & $\omega \chi \tau_{hw}$ \\
    $\phi$ & 
    - & $\pi/2$, shifted from \cite{athanasouli2022bifurcations} & 
    0.3802 & $\pi / (2\omega\chi \tau_{hw})$ \\
    \hline
    \multicolumn{2}{l}{Homeostatic parameters} & & \\
    \hline
    $\chi$     & $\chi$  & $1$, from \cite{athanasouli2023nrem} (varied)   & $1$ & $\chi / \chi$ \\
    \hline
   \multicolumn{2}{l}{REMS threshold parameter} & & \\
    \hline
    $\theta_R$ & - & $3$ Hz & 0.6    & {$\theta_R / R_{max}$}\\  
    \hline
    \multicolumn{2}{l}{Scaling parameters} & & \\
    \hline
    $c_1$ & - & - & 2.5 & $\tau_w/\tau_N$\\
    $c_2$ & - & - & 2 & $\tau_R/\tau_S$\\
    \hline
    \end{tabular}
    \label{tab:params_circadian}
\end{table}

\newpage
\section{$WN$-critical manifold geometry}\seclab{sec:WNgeometry}
In Figure \figref{fig:WN-manifold-disconnected}, we illustrate the development of the additional folds in the $WN$-critical manifold for a range of intermediate $\beta_R$ values at values of $c$ close to $-A$. Taking a slice through the $WN$-manifold at a fixed value of $c$ near $-A$, the development of additional folds shows as the development of two disjoint curves in the slice.   To clarify how the $WN$-critical manifold smoothly transitions through each slice, we provide a schematic animation in \textbf{animation\_WNmanifold.mp4.}

\begin{figure}[h]
\centering
\includegraphics[scale=1]{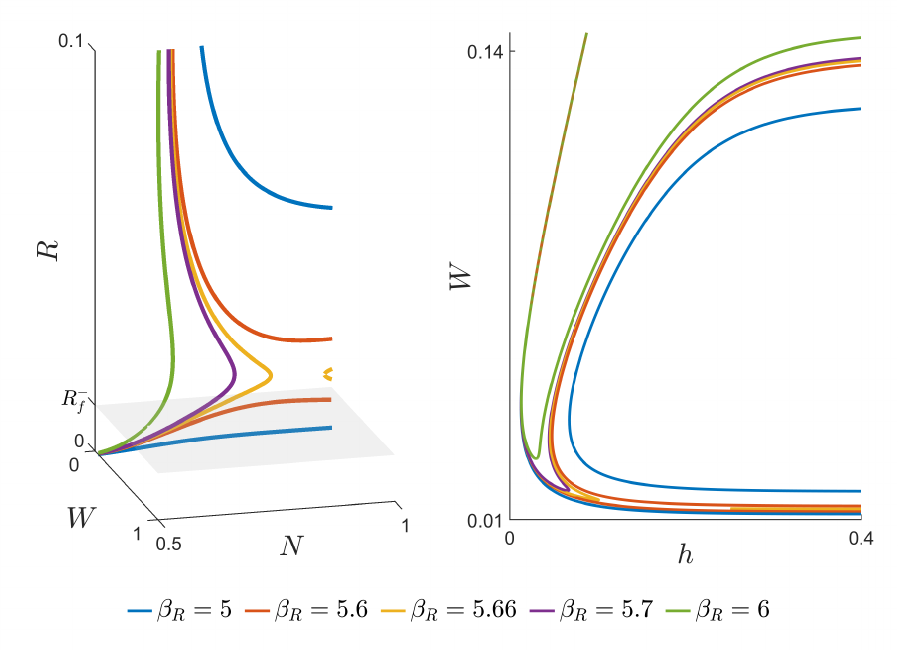}
\caption{The $WN$-critical manifold at  $c=-0.89$, plotted in the $W,N,R$- (left) and $h,W$-subspaces for five different values of $\beta_R$. }
\figlab{fig:WN-manifold-disconnected}
\end{figure}

\clearpage

\section{Fixed points in the three-dimensional fast-intermediate system near the fold in the $R$-critical manifold }\seclab{sec:3d-analysis}
We study how the eigenvalues of equilibria of \eqref{three-ts-fast-h-0} depend on the proximity of the equilibria to the lower fold $\mathcal{F}_R^-$.  More formally, consider some fixed $h$ and fixed $c$.  Fixing $c$ means that $S=S_\infty(c)$ is constant, and is unaffected by changes in $W, N$ or $R$.  Thus, the DBB model effectively becomes three-dimensional and we can study the eigenvalues of an equilibrium point $(W^*,N^*,R^*)$.  The linearisation of \eqref{three-ts-fast-h-0} about $(W^*,N^*,R^*)$ can be written as
\[
\begin{pmatrix}
    -1 & A & B \\ c_1 C & -c_1 & 0 \\ 
    \frac{1}{\varepsilon_R} D & \frac{1}{\varepsilon_R} E  & 
    \frac{1}{\varepsilon_R} F  
\end{pmatrix} 
\]
where $A=\frac{\partial W_\infty}{\partial N}(N^*,R^*)$, $B=\frac{\partial W_\infty}{\partial R}(N^*,R^*)$, $C=\frac{\partial N_\infty}{\partial W}(W^*)$, $D=\frac{\partial R_\infty}{\partial W}(W^*,N^*,R^*)$, $E=\frac{\partial R_\infty}{\partial N}(W^*,N^*,R^*)$, and $F=\frac{\partial R_\infty}{\partial R}(W^*,N^*,R^*) -1$. 

Using the identities $\arctanh(x)=\frac{1}{2}\ln\left(\frac{1+x}{1-x}\right)$ and $\sech^2(x)=\frac{4e^{2x}}{\left(e^{2x}+1\right)^2}$, and manipulating the $W_\infty,N_\infty$ and $R_\infty$ functions we find that at $(W^*,N^*,R^*)$,

\begin{align*}
   A & = -\frac{2g_{NW}W^*(1-W^*)}{\gamma_N \cosh^2(N^*/\gamma_N)}<0, & 
    B & = \frac{2g_{RW}W^*(1-W^*)}{\gamma_R\cosh^2(R^*/\gamma_R)} >0, \\  C & = -\frac{2g_{WN}N^*(1-N^*)}{\gamma_W\cosh^2(W^*/\gamma_W)} < 0, &
    D & = -\frac{2g_{WR}R^*(1-R^*)}{\gamma_W\cosh^2(W^*/\gamma_W)}<0, \\ E & = -\frac{2g_{NR}R^*(1-R^*)}{\gamma_N\cosh^2(N^*/\gamma_N)} < 0.
\end{align*}
These inequalities become important when determining properties of the eigenvalues of $(W^*,N^*,R^*)$, which are summarised in Supplementary Table \ref{tab:eigenvalues} and derived in more detail below.

The characteristic polynomial for an eigenvalue $\lambda$ is
\begin{align*}
    0=& -\lambda^3+\lambda^2\left(\frac{F}{\varepsilon_R}-1-c_1\right)+\lambda\left(-c_1+\frac{1}{\varepsilon_R}\left((1+c_1)F+BD+c_1CA\right)\right)+ \nonumber \\
    & \frac{c_1}{\varepsilon_R}\left(C(EB-FA)+F+BD\right).
\end{align*}
Close to $\mathcal{F}_R^-$, $F$ becomes small.  We consider $F$ of various `sizes', i.e. $F=F_0 \varepsilon_R^\alpha$, and find leading order approximations for the eigenvalues as $\alpha$ becomes large.  That is, for a range of $\alpha$, we assume as an ansatz that $\lambda = \frac{a_0}{\varepsilon_R^b}+a_1 +$h.o.t.,  and determine the coefficients $a_0,a_1$ and $b$ that solve the characteristic polynomial to leading order.  In each case, if $F<0$, then $(W^*,N^*,R^*) \in \mathcal{S}_R^a$.  If $F>0$, then $(W^*,N^*,R^*) \in \mathcal{S}_R^r$.  Our results are summarised in Supplementary Table \ref{tab:eigenvalues}, and outlined below.

\begin{table}
    \centering
    \begin{tabular}{ccc}
        \hline\hline
         \cellcolor{gray!50}  $\alpha=0$  &  \cellcolor{gray!50}$\lambda_1>0$, and $\lambda_{2,3}$ bounded& \\
           \cline{1-2}
       \cellcolor{gray!37.5}  $0<\alpha<1/2$  &  \cellcolor{gray!37.5}$\lambda_{1,2}>0$, and $\lambda_3<0$& \\
          \cline{1-2}
       \cellcolor{gray!25}  $\alpha=1/2$ &  \cellcolor{gray!25}$\operatorname{Re}(\lambda_{1,2})>0$, and $\lambda_3<0$& \\
          \cline{1-2}
        \cellcolor{gray!12.5}   $1/2<\alpha<1$ &  \cellcolor{gray!12.5}$\operatorname{Re}(\lambda_{1,2})>0$, and $\lambda_3<0$& \\
           \cline{1-2}
          \multirow{4}{*}{$\alpha\ge1$}&  $\lambda_{1,2}=a\pm bi, a>0$, and $\lambda_3<0$& \\
           &  $\lambda_{1,2} = \pm bi$ \textbf{(Hopf)}, and $\lambda_3<0$& \\
             &  $\lambda_{1,2}=a\pm bi, a<0$, and $\lambda_3<0$& $\uparrow \mathcal{S}_{WN}^n \in \mathcal{S}_R^r \uparrow$\\
       \midrule [4pt]
        
           &  $\lambda_{1,2}=a\pm bi, a<0$, and $\lambda_3<0$& $\downarrow \mathcal{S}_{WN}^n \in \mathcal{S}_R^- \downarrow$\\
            \cline{1-2}
       \cellcolor{gray!12.5}    $1/2<\alpha<1$ &  \cellcolor{gray!12.5}$\lambda_{1,2}=a\pm bi, a<0$, and $\lambda_3<0$& \\
           \cline{1-2}
       \cellcolor{gray!25}    $\alpha=1/2$&  \cellcolor{gray!25}$\operatorname{Re}(\lambda_{1,2,3})<0$& \\
            \cline{1-2}
         \cellcolor{gray!37.5}  $0<\alpha<1/2$&  \cellcolor{gray!37.5}$\lambda_{1,2,3}<0$& \\
            \cline{1-2}
          \cellcolor{gray!50} $\alpha=0$  &  \cellcolor{gray!50}$\lambda_1<0$, and $\lambda_{2,3}$ bounded& \\ 
           \hline\hline
    \end{tabular}
    \caption{Leading order approximations of the eigenvalues of $\mathcal{S}_{WN}^n$ (fixed $h$), grouped according to the proximity of $\mathcal{S}_{WN}^n$ to $\mathcal{F}_R^-$ (represented here by the thick black line).  As $\mathcal{S}_{WN}^n$ becomes closer to $\mathcal{F}_R^-$, the quantity $F:=\frac{\partial R}{\partial R_\infty}\big\lvert_{\mathcal{S}_{WN}^n}-1 = \varepsilon_R^\alpha F_0$ becomes small.}
    \label{tab:eigenvalues}
\end{table}

\paragraph{Case 1. $\alpha=0$}
In this case, $(W^*,N^*,R^*)$ is far from $\mathcal{F}_R^-$.  The leading order approximations of $\lambda$ are
\begin{itemize}
    \item $\lambda \sim O(1)$, satisfying 
$$0=(c_1+\lambda)^2 F + (c_1+\lambda)(F(1-c_1) +BD) +c_1C(EB-FA)$$ 
to leading order, and
    \item $\lambda=\frac{F}{\varepsilon_R}+O(1)$
\end{itemize}

\paragraph{Case 2. $ 0<\alpha<1/2$}
In this case we find that the eigenvalues to leading order are
\begin{itemize}
    \item $\lambda=-c_1\left(1+\frac{CE}{D}\right)+$h.o.t., and
    \item $\lambda=\frac{F_0}{\varepsilon_R^{1-a}}+$h.o.t., and
    \item $\lambda=-\frac{BD}{F_0\varepsilon_R^\alpha}+$h.o.t.
\end{itemize}
We have that $BD<0$ and $CE/D<0$.  For the parameters in  Supplementary Table \ref{tab:params_newnotation}, we also have that $CE/D>-1$.  Thus, there is one large real negative eigenvalue regardless of whether $(W^*,N^*,R^*)$ is above or below $\mathcal{F}_R^-$.  If $(W^*,N^*,R^*)$ is below $\mathcal{F}_R^-$, i.e. $F_0<0$, then the remaining two eigenvalues are also real and negative.  If $(W^*,N^*,R^*)$ is above $\mathcal{F}_R^-$, i.e. $F_0>0$, then the remaining two eigenvalues are real and positive.

\paragraph{Case 3. $\alpha=1/2$}
We find that the eigenvalues to leading order are
\begin{itemize}
    \item $\lambda=-c_1\left(1+\frac{CE}{D}\right)+$h.o.t., and
    \item $\lambda = \frac{1}{2\sqrt{\varepsilon_R}}\left(F_0 \pm \sqrt{4BD+F_0^2}\right)+$h.o.t.
\end{itemize}
There is a large, real negative eigenvalue, as with Case 2.  The remaining eigenvalues have negative real part if $(W^*,N^*,R^*)$ is below $\mathcal{F}_R^-$ and positive real part if $(W^*,N^*,R^*)$ is above $\mathcal{F}_R^-$.

\paragraph{Case 4. $1/2<\alpha<1$}
To leading order, the eigenvalues are
\begin{itemize}
    \item $\lambda=-c_1\left(1+\frac{CE}{D}\right)+$h.o.t., and
    \item $\lambda=\pm \frac{\sqrt{BD}}{\sqrt{\varepsilon_R}}+$h.o.t.
\end{itemize}
Again, there is a large, real negative eigenvalue.  To leading order, the remaining two eigenvalues are complex, as $BD<0$.  The leading order real part of the complex eigenvalues is $F_0/(2\varepsilon_R^{1-\alpha})+$h.o.t..  Thus, below $\mathcal{F}_R^-$, the complex eigenvalues have negative real part, and above $\mathcal{F}_R^-$, the complex eigenvalues have positive real part.

\paragraph{Case 5. $\alpha\ge1$}
In this case, $(W^*,N^*,R^*)$ is very close to $\mathcal{F}_R^-$.  The eigenvalues to leading order are the same as in Case 4.  However, we find that the leading order real part of the complex eigenvalues is $(c_1CE/D-1+F_0/\varepsilon_R^{1-\alpha})/2+$h.o.t..  We have that $CE/D<0$.  Below $\mathcal{F}_R^-$ (i.e. $F_0<0$), the leading real part of the complex eigenvalues is negative.  Above $\mathcal{F}_R^-$, the leading real part of the complex eigenvalues could be either positive or negative, depending on how close $(W^*,N^*,R^*)$ is to $\mathcal{F}_R^-$.  Very close to $\mathcal{F}_R^-$,  $F_0/\varepsilon_R^{1-\alpha}<1-c_1CE/D$ and the real part of the complex eigenvalues is negative.  That is, there is a small window where $(W^*,N^*,R^*)$ can exist on $\mathcal{S}_{R}^r$ and still have all its eigenvalues with negative real part.  To leading order, a Hopf bifurcation occurs on $\mathcal{S}_{R}^r$ just above $\mathcal{F}_R^-$, when $F = \varepsilon_R(1-c_1 CE/D)>0$. 

Here, we have emphasised the lower fold $\mathcal{F}_R^-$.  The above analysis can be applied to the upper fold $\mathcal{F}_R^+$, however, to the same effect.  In that case, the eigenvalues are `mirrored'; the Hopf bifurcation remains on $\mathcal{S}_{R}^r$, but is positioned just below $\mathcal{F}_R^+$.

\section{Fixed-$R$ approximation of the $WN$-critical manifold}\seclab{sec:fixedR_WNmanifold}
We define an approximation to the second layer problem 
(18) namely, 
\begin{subequations} \eqlab{three-ts-layer-2-approx}
    \begin{align}
        \frac{dW}{d\tilde{t}} &= W_\infty(N,R,S)  - W, \\
        \frac{dN}{d\tilde{t}} &= c_1 \cdot \left( N_\infty(W,S,h) - N \right),\\
        R & = \bar{R}, \\
        S &= \overline{S}_\infty, \\
        \frac{dh}{d\tilde{t}} &= 0,\\
     c(t) & = A \cos \lp \omega \lp - \phi\rp \rp.
    \end{align}
\end{subequations}
where $R = \bar{R}$ takes the value either $0$ or $1$, providing a good approximation to $\mathcal{S}_R^-$ and $\mathcal{S}_R^+$, respectively.  In this approximated system \eqref{three-ts-layer-2-approx}, one can find equivalent manifold structures to those from the 
second layer problem (18).
For these approximated manifolds, we add an $\bar{R}$ subscript to the manifold name, i.e. $\mathcal{M}_{WN\bar{R}}$, $\mathcal{S}_{WN\bar{R}}$ and $\mathcal{F}_{WN\bar{R}}$.  Where it is necessary to specify the value assigned to $\bar{R}$, this is indicated in the manifold name, e.g. $\mathcal{M}_{WN0}$ for $\bar{R}=0$.  The approximated $WN$-critical manifold and its subsets are independent of $\beta_R$.  

The geometry of the approximated $WN$-critical manifold is considerably simpler than that of the $WN$-critical manifold.  In the approximate system, nullclines on the $(W,N)$-plane occur for $\frac{dN}{dW}=0$ and $\frac{dN}{dW} \rightarrow \infty$, where $\frac{dN}{dW} = \frac{dN / d\tilde{t}}{dW / d\tilde{t}}$, i.e.  
\begin{subequations}\eqlab{eq:nullclines}
\begin{align*}
    \mathcal{N}_0 & = \left\lbrace (W,N) \ \lvert \ N = \frac{1}{2}
 + \frac{1}{2}\tanh\lp - g_{WN} C_W(W)  - g_{SN} C_S(\overline{S}_\infty) + k_1 + k_2 h \rp \right\rbrace ,\\
    \mathcal{N}_\infty & = \left\lbrace (W,N) \ \lvert \ N = \gamma_N \arctanh \lp \frac{1}{g_{NW}} \lp 
     g_{RW} C_R(\bar{R})   + g_{SW} C_S(\overline{S}_\infty) + \beta_W - \frac{1}{2}\ln\lp \frac{W}{1-W}\rp\rp\rp \right \rbrace .
\end{align*}
\end{subequations}
The $\tanh$-$\arctanh$ nature of the nullclines means that, for both $\bar{R}=0$ and $\bar{R}=1$, there must exist one, two or three equilibria.  Accordingly, \figref{fig:approximated-layer-problem}(a,b) shows that, for both $\bar{R}=0,1$, the approximated $WN$-critical manifolds appear as Z-shaped surfaces in the $h,c,W$-subspace.  On these surfaces, $\mathcal{F}_{WN\bar{R}}$ appear as fold curves, satisfying
\begin{subequations}
\begin{align*}
\frac{1}{2} \ln \left(\frac{W_{b\bar{R}}^{\pm}}{1-W_{b\bar{R}}^{\pm}}\right) &= g_{RW} \tanh \frac{\bar{R}}{\gamma_R}-g_{NW} \tanh \frac{N_{b\bar{R}}^{\pm}}{\gamma_N}+g_{SW}\tanh \frac{S_\infty(c)}{\gamma_S}+\beta_W, \\
\frac{1}{2} \ln \left(\frac{N_{b\bar{R}}^{\pm}}{1-N_{b\bar{R}}^{\pm}}\right) &= -g_{WN} \tanh \frac{W_{b\bar{R}}^{\pm}}{\gamma_W}-g_{SN} \tanh \frac{S_\infty(c)}{\gamma_S}+k_1 + k_2 h,
\end{align*}
\end{subequations}
and the non-hyperbolicity condition
\begin{align} \label{eq:chap9-WNfold-nonhyp}
    \frac{\gamma_N \gamma_W}{g_{NW} g_{WN}} &= 4 W_{b\bar{R}}^{\pm}(1-W_{b\bar{R}}^{\pm})N_{b\bar{R}}^{\pm}(1-N_{b\bar{R}}^{\pm}) \sech^2\left(\frac{N_{b\bar{R}}^{\pm}}{\gamma_N}\right) \sech^2 \left(\frac{W_{b\bar{R}}^{\pm}}{\gamma_W} \right).
\end{align}
Here we have chosen the convention that $W_{b\bar{R}}^- < W_{b\bar{R}}^+$.  From our observations, this implies that $N_{b\bar{R}}^- > N_{b\bar{R}}^+$.  

\begin{figure}
    \centering
    \includegraphics[width=1\linewidth]{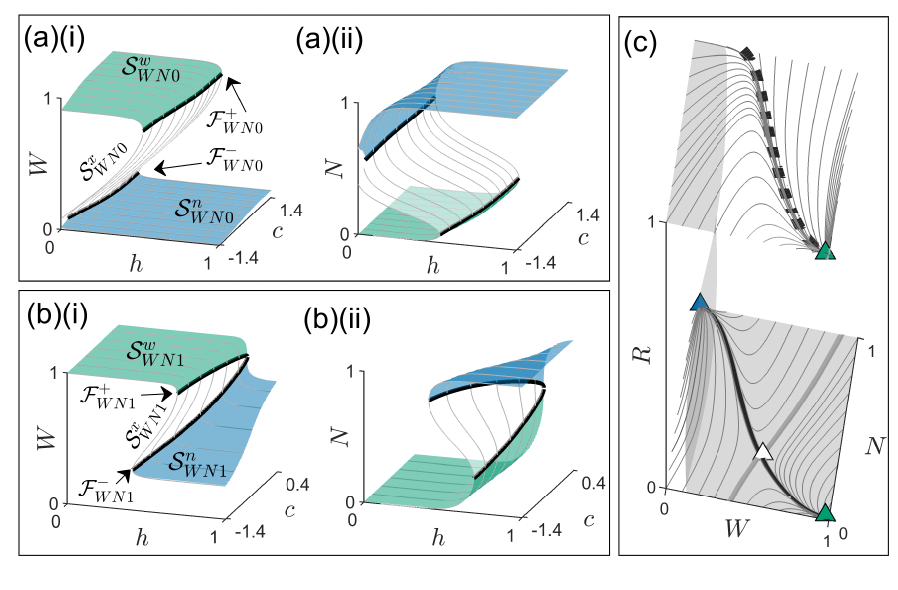}
    \caption{The approximated $WN$-critical manifold, $\mathcal{M}_{WN\bar{R}}$, for $\bar{R}=0$ (a) and $\bar{R}=1$ (b), projected onto the $(h,c,W)$- and $(h,c,N)$-subspaces, respectively ((i) and (ii)).  (c) Solutions to the approximated layer problem \eqref{three-ts-layer-2-approx} with $h=0.5$ and $c=0$, projected onto the $(W,N,\bar{R}=\{0,1\})$ planes, alongside the $R$-critical manifold (grey surface, $\beta_R=3$).  On the $(W,N,\bar{R}=0)$ plane, the approximated $WN$-critical manifold appears as three fixed points, connected by heteroclinic orbits (black).  The local stable manifolds (thick grey lines) of the saddle fixed point  acts as a separatrix.  On the $(W,N,\bar{R}=1)$ plane, a `ghost channel' (black dotted line) is present, through which trajectories are funnelled towards the single `wake' fixed point. }  
    \figlab{fig:approximated-layer-problem}
\end{figure}

The curves $\mathcal{F}_{WN\bar{R}}^\pm$ are disjoint for $\bar{R}=0, \forall c\in[-A,A]$.   For $\bar{R}=1$, $\mathcal{F}_{WN1}^\pm$ are disjoint over the range of $c$ that one would expect during sleep (i.e. $c<0$, as sleep tends to occur around the circadian minimum).  Thus, for both $\bar{R}=0,1$, the fold curves $\mathcal{F}_{WN\bar{R}}^\pm$ divide $\mathcal{S}_{WN\bar{R}}$ into three subsets
\begin{align*}
    \mathcal{S}_{WN\bar{R}}^w  &= \left\{W,N,\bar{R},S,h,c)\in S_{WN\bar{R}}  \ \Big\lvert \  \  W >W_{b\bar{R}}^+, N<N_{b\bar{R}}^+\right \},\\
    \mathcal{S}_{WN\bar{R}}^n  &= \left\{W,N,\bar{R},S,h,c)\in S_{WN\bar{R}}  \ \Big\lvert \  \  N >N_{b\bar{R}}^-, W<W_{b\bar{R}}^-\right \},\\
    \mathcal{S}_{WN\bar{R}}^x  &= \left\{W,N,\bar{R},S,h,c)\in S_{WN\bar{R}}  \ \Big\lvert \  \ W_{b\bar{R}}^- < W  < W_{b\bar{R}}^+, N_{b\bar{R}}^+ <N<N_{b\bar{R}}^-\right \}.
\end{align*}
We observe that $\mathcal{S}_{WN\bar{R}}^w$ is attracting, and exists for high values of $W$ ($W\simeq 1$) and low values of $N$ ($N\simeq 0$); we will refer to it as the `wake' branch of  $\mathcal{S}_{WN\bar{R}}$.  We also observe that $\mathcal{S}_{WN\bar{R}}^n$ is attracting and exists for high values of $N$ ($N\simeq 1$) and relatively low values of $W$; we will refer to it as the `NREMS' branch of  $\mathcal{S}_{WN\bar{R}}$.  Compared to $\mathcal{S}_{WN0}^n$, $\mathcal{S}_{WN1}^n$ exists for larger values of $W$.  Finally,  $\mathcal{S}_{WN\bar{R}}^x$ is repelling, and connects the wake and NREMS branches of  $\mathcal{S}_{WN\bar{R}}$; we will refer to it as the `saddle' branch of  $\mathcal{S}_{WN\bar{R}}$.  

For fixed $h$ and $c$, $\mathcal{S}_{WN\bar{R}}$ appears as a set of disjoint points.  In light of this, we will refer to the wake, NREMS and saddle branches of $\mathcal{S}_{WN\bar{R}}$ as wake, NREMS and saddle fixed points when considering particular fixed values of $h$ and $c$.  We illustrate these fixed points in the $W,N,\bar{R}$-subspace for $h=0.5, c=0$ (\figref{fig:approximated-layer-problem}(c)).  There, the wake, NREMS and saddle fixed points, inheriting their stability from the respective wake, NREMS and saddle branches of $\mathcal{S}_{WN\bar{R}}$, organise solutions of the approximated system  \eqref{three-ts-layer-2-approx}.  For $\bar{R}=0$ (and $h=0.5,c=0$), heteroclinic orbits connect the saddle fixed point to each of the wake and NREMS fixed points.  The local stable manifold of the saddle fixed point forms a separatrix that divides the $(W,N,\bar{R}=0)$ plane.  On the $(W,N,\bar{R}=1)$ plane, a single wake fixed point is the only formal attractor; however, a `ghost channel' \cite{Koch_2024}, reminiscent of a heteroclinic orbit destroyed at $\mathcal{F}_{WN1}^-$, persists and funnels solutions of \eqref{three-ts-layer-2-approx} towards the wake fixed point.

\section{Solution to the Diniz Behn \& Booth model for $\beta_R=8$}\seclab{sec:standard_soln}
The animation shown in \textbf{animation\_standard\_soln.mp4} depicts the solution to the Diniz Behn \& Booth model with $\beta_R=8$, as described in
Section 4 and shown in Fig. 7.
The leftmost panels show the timeseries for each variable.  The state (either wake, NREMS or REMS) of the model is shown above the timeseries.  The central panel shows the $WN$-critical manifold in light blue, and the slice through the $WN$-critical manifold at the current value of $h$ is highlighted as a dark blue line.  The trajectory is shown in black.  The rightmost panels show two different views of the $R$-critical manifold in red, the slice of the $WN$-critical manifold at the current value of $h$ in blue and the trajectory in black.

\newpage
\section{Metrics for REMS duration}\seclab{sec:REMSmetrics}
In Section 6,
we describe two metrics for REMS duration.  Here, we illustrate these metrics geometrically.  
\begin{figure}[h]
    \centering
    \includegraphics[width=0.8\linewidth]{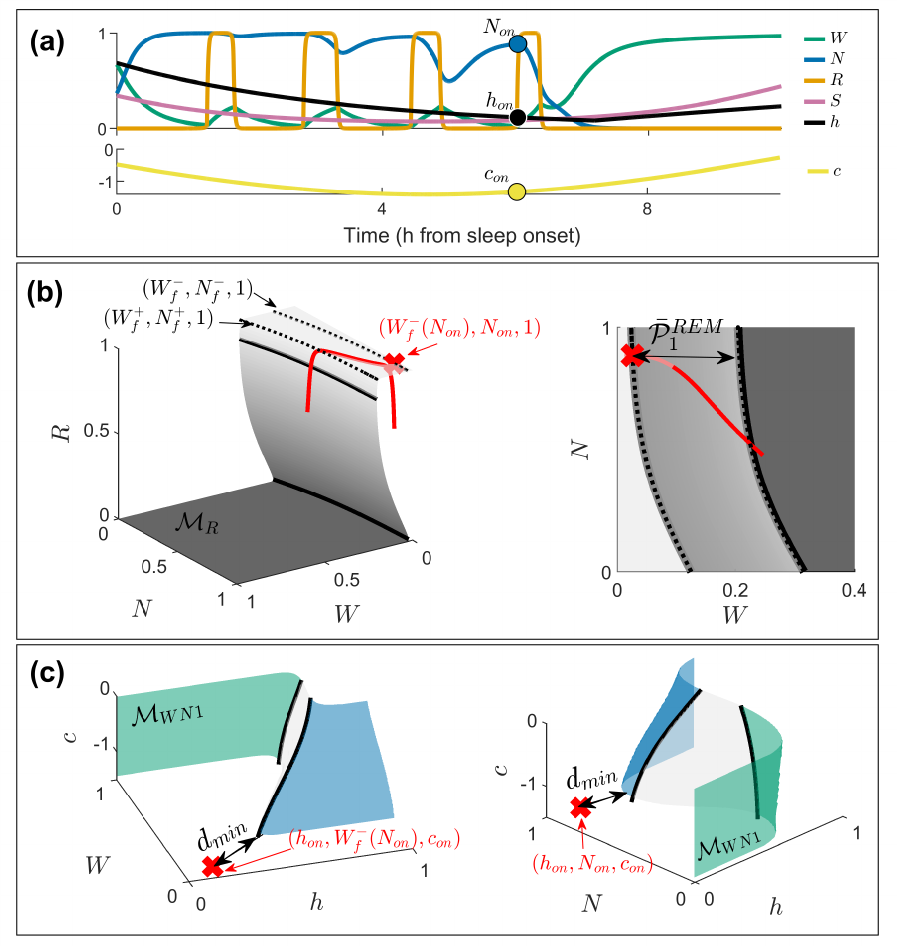}
    \caption{\textbf{Metrics for rapid eye movement sleep (REMS) duration in the Diniz Behn \& Booth (DBB) model.} (a) Example solution to the DBB model, illustrating the points $N_{on},h_{on},c_{on}$ that would be used to calculate metrics for the duration of the 4th REMS bout. (b) The `width' of the $R$-critical manifold during REMS is given by $\bar{\mathcal{P}}_1^{REM}:=W_f^+(N_{on})-W_f^-(N_{on})$.  (c) The metric $d_{min}$ is the shortest distance between the point $(W,N,h,c)=(W_f^-(N_{on}),N_{on},h_{on},c_{on})$ and the approximated $WN$-critical manifold $\mathcal{M}_{WN1}$.}
    \figlab{fig:REMSmetrics}
\end{figure}

\newpage
\section{Solution to the modified Diniz Behn \& Booth model, showing progressive REMS lengthening}\seclab{sec:modified_soln}
The animation shown in \textbf{animation\_modified\_soln\_REMS\_lengthening.mp4} depicts the modified solution to the Diniz Behn \& Booth model as described in \figref{fig:REM-modification}.  The formatting of the animation is the same as in Supplementary \secref{sec:standard_soln}.  


\end{document}